\documentclass[11pt]{article} 
\usepackage{babel}
\usepackage{amsmath}
\usepackage{lmodern}
\usepackage[T1]{fontenc}
\usepackage[babel=true]{microtype}
\usepackage{amsxtra}%
\usepackage{amsfonts}%
\usepackage{amssymb}%
\usepackage{amsthm}
\usepackage{graphicx}
\usepackage[numbers,sort&compress]{natbib}
\usepackage{epstopdf}
\usepackage{color,hyperref}
\hypersetup{colorlinks,breaklinks,
	linkcolor=blue,urlcolor=blue,
	anchorcolor=blue,citecolor=blue}

\usepackage{xcolor}

\usepackage{subcaption}
\usepackage{appendix}
\usepackage{enumerate}
\usepackage[font=footnotesize]{caption}
\usepackage{calc}
\usepackage{accents}

\usepackage[margin=0.75in]{geometry}

\newcommand{\eps}{\varepsilon}
\newcommand{\Z}{\mathbb{Z}}

\newcommand{\R}{\mathbb{R}}

\newcommand{\C}{\mathbb{C}}

\newcommand{\El}{\mathcal{L}}

\renewcommand{\Re}{\mathrm{Re} \,}
\renewcommand{\Im}{\mathrm{Im} \,}

\def\XXint#1#2#3{{\setbox0=\hbox{$#1{#2#3}{\int}$ }
		\vcenter{\hbox{$#2#3$ }}\kern-.6\wd0}}

\newtheorem*{thm*}{Theorem}

\newtheorem{prop}{Proposition}
\newtheorem{lemma}[prop]{Lemma}
\newtheorem{corollary}[prop]{Corollary}

\newtheorem{thmlocal}[prop]{Theorem}

\numberwithin{equation}{section}
\numberwithin{prop}{section}

\newcommand{\clin}{c_{\mathrm{lin}}}
\newcommand{\nulin}{\nu_\mathrm{lin}}
\newcommand{\etalin}{\eta_\mathrm{lin}}
\newcommand{\uwt}{\mathbf{u}_\mathrm{wt}}
\newcommand{\utw}{\mathbf{u}_\mathrm{tw}}
\newcommand{\ufr}{\mathbf{u}_\mathrm{fr}}
\newcommand{\upl}{\mathbf{u}_\mathrm{pl}}

\newcommand{\U}{\mathbf{U}}

\renewcommand{\u}{\mathbf{u}}

\newcommand{\w}{\mathbf{w}}

\newcommand{\re}{\mathrm{e}}
\newcommand{\ri}{\mathrm{i}}
\newcommand{\de}{\mathrm{d}}

\newcommand{\cps}{c_\mathrm{ps}} 
\newcommand{\etaps}{\eta_\mathrm{ps}}
\newcommand{\Ups}{\mathbf{u}_\mathrm{ps}}

\newcommand{\f}{\mathrm{f}}
\newcommand{\bb}{\mathrm{b}}
\newcommand{\rr}{\mathrm{r}}
\newcommand{\lr}{\mathrm{l}}

\newcommand\extrafootertext[1]{%
	\bgroup
	\renewcommand\thefootnote{\fnsymbol{footnote}}%
	\renewcommand\thempfootnote{\fnsymbol{mpfootnote}}%
	\footnotetext[0]{#1}%
	\egroup
}

\begin{document}
	\begin{center}
		{\fontsize{15}{15}\fontseries{b}\selectfont{Spectral stability of pattern-forming fronts in the FitzHugh--Nagumo system}}\\[0.2in] 
		Montie Avery$^1$, Paul Carter$^2$, Bj\"orn de Rijk$^3$, and Arnd Scheel$^4$ \\[0.1in]

	\textit{\footnotesize 
		$^1$Department of Mathematics, Emory University,  Atlanta, GA, USA \\
		$^2$Department of Mathematics, University of California, Irvine, 340 Rowland Hall, Irvine, CA, USA \\
		$^3$Department of Mathematics, Karlsruhe Institute of Technology, Englerstra{\ss}e 2, 76131 Karlsruhe, Germany \\
        $^4$School of Mathematics, University of Minnesota, Twin Cities
	}
	\end{center}
	
	\begin{abstract}
Recent works have established versions of the \emph{marginal stability conjecture}, which asserts that propagation speeds and selected patterns in invasion processes resulting from localized perturbations to unstable states can be predicted by finding coherent front solutions which satisfy appropriate marginal spectral stability criteria. In this work, we rigorously establish these spectral criteria for the first time for pattern-forming fronts, namely large-amplitude pulled and pushed fronts in the FitzHugh--Nagumo system. This completes existing nonlinear stability and selection results of these fronts over wide ranges of parameter values. Technically, we identify spectral properties by studying the geometry of decaying solutions to the linearized equation via exponential dichotomies both near periodic wave trains in the wake and near the front interface. We combine this with a far-field/core decomposition to rule out eigenvalues bifurcating from the essential spectrum in the pulled case. Our approach  provides a blueprint for verifying marginal spectral stability criteria for fronts in systems with multiple timescales. 
	\end{abstract}
	
	\section{Introduction} \label{sec:introduction}
	
	The FitzHugh--Nagumo (FHN) system 
    \begin{align}
    \begin{split}
        u_t &= u_{xx} + f(u)-w \\
        w_t &= \eps (u - \gamma w - a)
        \end{split} \label{e: FHN}
    \end{align}
    with cubic nonlinearity $f(u) = u(u-a)(1-u)$ and parameters $\eps,\gamma,a > 0$ is a fundamental model for excitable or oscillatory media far from equilibrium, originally introduced~\cite{FitzHugh, Nagumo} as a simplification of the Hodgkin--Huxley model for signal propagation along nerve fibers. Variants of the equation have since been used to study phenomena ranging from oxidation on metallic surfaces~\cite{Oxidation1, Oxidation2}, cardiac arrhythmias~\cite{Cardiac}, and turbulent pipe flows~\cite{Barkley}. Here, we are interested in the parameter regime $0 < a < \frac{1}{2}, 0 < \gamma < 4$, and $0 < \eps \ll 1$, which models oscillatory media with two time scales. The planar ODE governing $x$-independent solutions to~\eqref{e: FHN} has a unique unstable fixed point $(u,w) = (a,0)$ and a family of periodic orbits representing temporal relaxation oscillations. The full system~\eqref{e: FHN} may then be viewed as a continuum limit of an array of nonlinear relaxation oscillators coupled diffusively. 

    In collections of coupled oscillators, one often observes synchronization. If all oscillators are active with the same temporal period, we say the collection is \emph{frequency synchronized}. If, more strongly, all of the oscillators also have the same phase, we say the collection is \emph{phase synchronized}. Synchronization phenomena play a central role in the long-time dynamics of coupled oscillators; see for instance experiments across the sciences 
    described in~\cite{bzdroplets,electricgrid,millenium,strogatzhuygens,Hammond2007,epilepsy}.

    In~\eqref{e: FHN}, traveling wave-train solutions $\uwt(x,t) = (u_\mathrm{wt} (x-ct), w_\mathrm{wt}(x - ct))$ encode frequency synchronization: each oscillator $\u(x,t)$ oscillates with the same temporal frequency, but their phase is modulated spatially in a coherent fashion. Spectral and nonlinear stability of these wave trains has been established~\cite{eszter1999evans, FHNSpectralWT, FHNpulled, alexopoulos2024nonlinear, Li2026}, demonstrating that they encode stable frequency synchronization.

\begin{figure}
        \centering
        \includegraphics[width=0.75\linewidth]{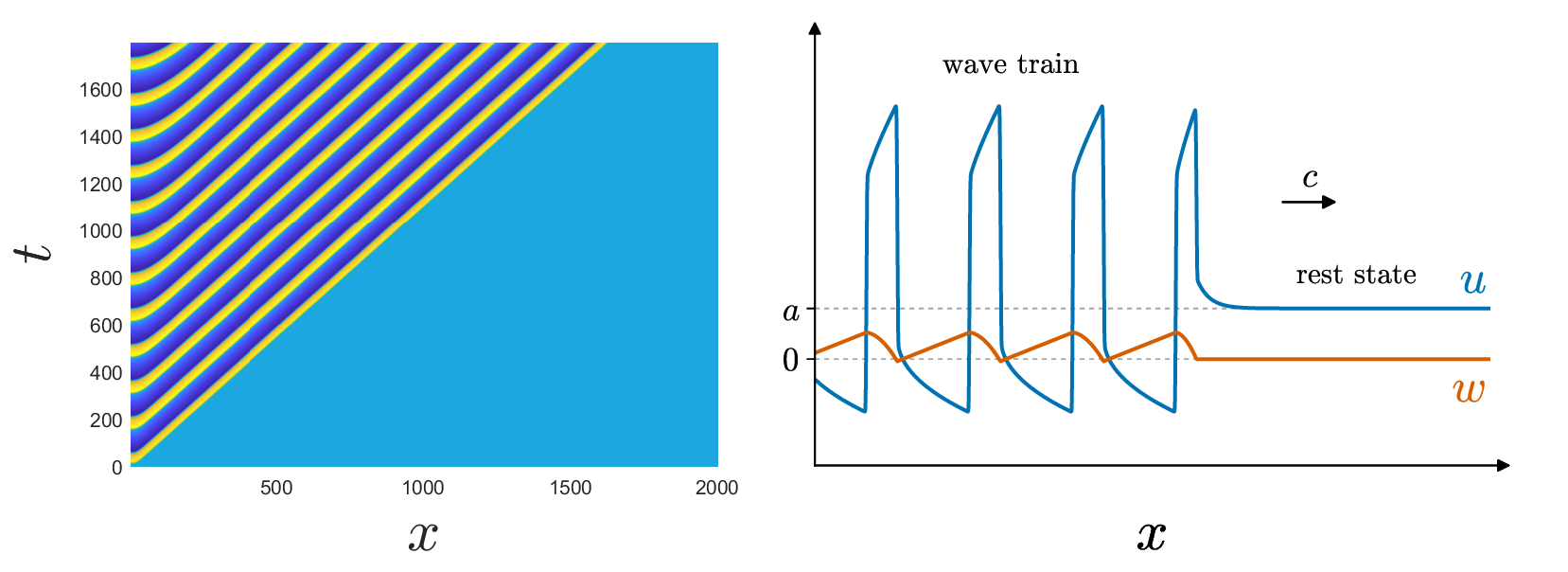}
        \caption{Left: spacetime plot of the values of $u(x,t)$ from a simulation of~\eqref{e: FHN RD} starting from a small perturbation of the unstable rest state localized near the left boundary, with parameter values $a = 0.28, \gamma = 0.1$, and $\eps = 0.005$. The solution develops into a pushed invasion front which selects a periodic wave train in its wake. Right: a schematic of the $u$ and $v$ components of this invasion front.  }
        \label{fig:spacetime_and_schematic}
    \end{figure}

    Here, beyond stability of the wave train, we are motivated by the question: how does a wave-train solution arise from initial conditions that are not necessarily close to a perfect wave-train solution? Numerical simulations indicate that localized perturbations of the homogeneous unstable state $(u,w) = (a,0)$ nucleate spatial spreading with a selected speed $c_*$, and this spatial spreading is modulated by the oscillatory dynamics to create periodic wave trains in the wake of the spreading process. One therefore observes coherent \emph{invasion fronts}, which describe the invasion of the unstable state by a stable wave train; see Figure~\ref{fig:spacetime_and_schematic}. These invasion fronts provide a mechanism for an initial localized disturbance to generate a stable wave train. Our aim here is to establish stability of this mechanism through the analysis of spectral stability of these invasion fronts. 

    Invasion fronts of this type were constructed as traveling wave solutions $\ufr(x-ct)$ to~\eqref{e: FHN} in~\cite{CarterScheel}. Actually, for fixed $a, \gamma, \eps$, there exists a one-parameter family of invasion fronts (up to spatial translations), parametrized by the speed $c$ of the front. This is typical for fronts invading unstable states, which can be seen by dimension-counting arguments, and presents a challenge in identifying which of these many fronts attract localized perturbations of the unstable state. The \emph{marginal stability conjecture} asserts that only those fronts whose dynamics in the leading edge or front interface (rather than in the wake, behind the front) are marginally stable in an appropriate sense are relevant for the evolution of localized initial conditions; see~\cite{AHSReview} for a survey of selection mechanisms for invasion fronts. Our interest here is therefore not only in proving stability of any front, but in identifying precisely which fronts are selected by localized initial conditions as predicted by the marginal stability conjecture. This conjecture is verified rigorously for some of the fronts we consider here~\cite{FHNPushed}, and has been established quite generally for somewhat simpler fronts that leave spatially constant states in their wake~\cite{AveryScheelSelection, AverySelectionRD}. 

    Before stating our main results, first we review the existence of invasion fronts in~\eqref{e: FHN}, from~\cite{CarterScheel}. To compress notation, write~\eqref{e: FHN} as a (degenerate) reaction-diffusion system for $\mathbf{u} = (u,w)$, 
    \begin{align}
        \u_t = D \u_{xx} + F(\u; a, \gamma, \eps), \quad D = \begin{bmatrix}
        1 & 0 \\
        0 & 0     
        \end{bmatrix},
        \quad F(\u; a, \gamma, \eps) = \begin{pmatrix}
            f(u)-w \\
            \eps(u - \gamma w - a)
        \end{pmatrix}, \quad x \in \R, \quad t>0. \label{e: FHN RD}
    \end{align}
    There are two distinct types of invasion fronts which may be selected according to the marginal stability conjecture: the marginal stability may arise from the leading edge of the front, encoded in essential spectrum, in which case the front is said to be \emph{pulled} by its tail; or the marginal stability may arise from a discrete mode localized near the front interface, encoded in point spectrum, in which case the front is said to be \emph{pushed}. 

    Stability of the rest state $\u_0 := (a,0)^\top$ in the leading edge of the front is characterized by the \emph{linear dispersion relation} given by
   \begin{align} \label{e:def_lin_disp}
      d_{c}(\lambda, \nu) = \det \left(D \nu^2 + c \nu I + F'(\u_0) - \lambda I \right).
   \end{align}
   The spectrum of the linearization about $\u_0$ in $L^2(\R)$ is found by solving $d_c(\lambda, ik) = 0$ for $\lambda(ik)$ with $k \in \R$. Measuring perturbations in an exponentially weighted norm $\| u \| = \| e^{\eta \cdot} u \|_{L^2}$ can change the stability properties: the spectral curve is now given by $d_c(\lambda, ik - \eta) = 0$. To detect marginal pointwise stability in the leading edge, one can try to choose the speed $c$ and an optimal exponential weight $\eta$ so that the right most edge of the spectral curve $\lambda_\eta(ik)$ touches the imaginary axis. In typical cases, this corresponds to locating \emph{pinched double roots} of the dispersion relation on the imaginary axis, that is, finding $(\clin, \omega_\mathrm{lin},  \nulin) \in \R^2 \times \C$ such that 
   \begin{align*}
       d_{\clin}(i \omega_\mathrm{lin}, \nulin) = 0, \qquad \partial_\nu d_{\clin}(i \omega_\mathrm{lin}, \nulin) = 0,
   \end{align*}
   additionally satisfying a ``pinching condition''; for more details, see~\cite[Section 2]{AHSReview}. For~\eqref{e: FHN RD} in our parameter range, $\omega_\mathrm{lin} = 0$, and $\nulin = - \etalin \in \R$ corresponds to the optimal choice of exponential weight parameter needed to make the spectrum marginally stable. For $c > \clin$, $\u_0$ is strictly stable in an optimal exponentially weighted space, while it is unstable in all exponentially weighted spaces for $c < \clin$. Moreover, we have the approximations~\cite{CarterScheel}
   \begin{align} \label{e:approx_pulled}
       \left|\clin - 2\sqrt{a(1-a)}\right| \leq C\eps, \qquad \left|\etalin - \sqrt{a(1-a)}\right| \leq C\eps,
    \end{align}
    for some $C>0$.
        
    Depending on the values of $a, \gamma$ and $\eps$,~\eqref{e: FHN RD} may exhibit pushed or pulled invasion fronts, as established in the following results. 

    \begin{thmlocal}[Existence of pulled pattern-forming fronts {\cite[Theorem 1.2]{CarterScheel}}]\label{t: existence pulled}
        Fix $(3-\sqrt{6})/6 < a < \frac{1}{2}$ and $0 < \gamma < 4$. There exists $\eps_0 > 0$ such that for all $\eps \in (0,\eps_0)$ system~\eqref{e: FHN RD} admits a traveling-front solution $\u(x,t) = \upl(x-\clin t)$ with smooth profile $\upl \colon \R \to \R^2$ satisfying the following properties:
\begin{itemize}
    \item[(i)] \emph{(Left asymptotics).} There exists a constant $\eta > 0$ such that        \begin{align}\label{eq:asymp_est_wt}
            \upl(\xi) = \uwt(\xi) + \mathrm{O}(\re^{\eta \xi}), \qquad \xi \to -\infty, 
        \end{align}
    where $\u(x,t) = \uwt(x - \clin t)$ is a wave-train solution of~\eqref{e: FHN RD} with smooth profile $\uwt \colon \R \to \R^2$ of minimal period $L > 0$.
    \item[(ii)] \emph{(Right asymptotics).} There exist a constant $\eta > 0$ and vectors $\u_1 \in \R^2 \setminus \{0\}$, $\u_2 \in \R^2$ such that   \begin{align}\label{eq:asymp_est_front}
        \upl(\xi) = \u_0 + \left(\u_1 \xi + \u_2 \right) \re^{-\etalin \xi} + \mathrm{O}(\re^{-(\etalin + \eta) \xi}), \qquad \xi \to \infty .
    \end{align}
    \item[(iii)] \emph{(Marginal spectrum of rest state in leading edge).} The linear dispersion relation expands as
    \begin{align} \label{eq:lin_disp_rel_expansion}
        d_{\clin}(\lambda, \nu-\etalin) = -d_{10} \lambda + d_{02} \nu^2 + \mathrm{O}(\nu^3, \lambda^2, \lambda \nu)
    \end{align}
    near $\lambda = \nu = 0$, with coefficients $d_{10},d_{02} \in \R$ satisfying $d_{10} d_{02} > 0$. 
    \end{itemize}
    \end{thmlocal}
    Condition (iii) implies that the linear dispersion relation with $c = \clin$ has a pinched double root at $\lambda = 0, \nu = -\etalin$. Therefore, the leading edge is marginally spectrally stable at the speed $\clin$, and so this front is pulled.


    \begin{thmlocal}[{Existence of pushed pattern-forming fronts~\cite[Theorem 1.3]{CarterScheel}}]\label{t: existence pushed}
		Fix $0 < a < \frac{1}{3}$ and $0 < \gamma < 4$. There exist constants $C_0,\eps_0 > 0$ such that for all $\eps \in (0,\eps_0)$ system~\eqref{e: FHN RD} admits a traveling-front solution $\u(x,t) = \Ups (x - \cps t)$ with wave speed $\cps > 0$ satisfying
        \begin{align} \label{e:approx_pushed}
        \left|\cps - \frac{1+a}{\sqrt{2}}\right| \leq C_0\eps
        \end{align}
        and smooth profile $\Ups \colon \R \to \R^2$ obeying the following properties:
    \begin{itemize}
    \item[(i)] \emph{(Left asymptotics).} There exists a constant $\eta > 0$ such that        \begin{align}\label{eq:asymp_est_wt_pushed}
            \Ups(\xi) = \uwt(\xi) + \mathrm{O}(\re^{\eta \xi}), \qquad \xi \to -\infty, 
        \end{align}
    where $\u(x,t) = \uwt(x - \cps t)$ is a wave-train solution of~\eqref{e: FHN RD} with smooth profile $\uwt \colon \R \to \R^2$ of minimal period $L > 0$.
    \item[(ii)] \emph{(Right asymptotics).} There exists a constant $\etaps > 0$ with
    \begin{align} \label{e:approx_pushed_2}
    \left|\etaps - \frac{1-a}{\sqrt{2}}\right| \leq C_0\eps
    \end{align}
    such that
    \begin{align}\label{eq:asymp_est_front_pushed}
        \Ups(\xi) = \u_0 + \mathrm{O} ( \re^{-\etaps \xi}  ), \qquad \xi \to \infty. 
    \end{align}
    \item[(iii)] \emph{(Marginal point spectrum).} We have $\etaps > \etalin$ and $\cps > \clin$.
    \end{itemize}
	\end{thmlocal}
    The fact that $\cps>\clin$ implies that the essential spectrum in the leading edge can be fully stabilized with an exponential weight. Similarly, the fact that the front decay rate $\etaps$ is stronger than $\etalin$ yields that the derivative of the front is localized enough to contribute to an eigenvalue at the origin, even in a weighted space which shifts the essential spectrum into the left half plane. Thus, (iii) implies that the front has marginally stable point spectrum, and so is pushed.
    

    In addition to the distinction between pushed and pulled fronts, traveling wave trains in~\eqref{e: FHN RD} come in two distinct types. \emph{Phase waves} may be thought of as spatial modulations of the homogeneous relaxation oscillations. In contrast, interactions between adjacent layers of \emph{trigger waves} induce earlier departures from the slow plateaus than would occur for homogeneous oscillations. Wave trains in~\eqref{e: FHN RD} are of phase type when $c > c_*(a)$ and of trigger type when $c \in (0,c_*(a))$, provided $\eps > 0$ is sufficiently small, where
    \begin{align}\label{eq:cstardef}
        c_*(a) = \sqrt{\frac{1-a+a^2}{2}}.
    \end{align}
    Comparing front speeds to this transition value, one finds that the pushed fronts of Theorem~\ref{t: existence pushed} always select phase waves, and the pulled fronts of Theorem~\ref{t: existence pulled} select phase waves when $(3-\sqrt{5})/6<a<\frac{1}{2}$. Spectral stability of trigger waves in~\eqref{e: FHN RD} with $\gamma = 0$ was shown in~\cite{eszter1999evans}, while spectral stability of phase waves with $\gamma \neq 0$ has been recently established in~\cite{FHNSpectralWT}. We focus here on invasion fronts which select phase waves, but expect that our methods could be used to prove analogous results for fronts selecting trigger waves. 

    Our main results may be summarized as follows. 
    \begin{thmlocal}[Spectral stability of pulled fronts]\label{t: pulled}
        Fix $(3-\sqrt{5})/6 < a < \frac{1}{2}$, $0 < \gamma < 4$. For $\eps > 0$ sufficiently small, the pulled fronts $\upl(\xi)$ of Theorem~\ref{t: existence pulled} are marginally spectrally stable in optimal exponentially weighted spaces, with one branch of neutral essential spectrum associated to the spreading in the leading edge, and another associated to the diffusive stability of the periodic wave train in the wake.
    \end{thmlocal}

    \begin{thmlocal}[Spectral stability of pushed fronts]\label{t: pushed}
        Fix $0 < a < \frac{1}{3}$ and $0 < \gamma < 4$. For $\eps > 0$ sufficiently small, the pushed fronts of Theorem~\ref{t: existence pushed} are spectrally stable in optimal exponentially weighted spaces, with one branch of neutral essential spectrum associated to the diffusive stability of the periodic wave train in the wake, and a translational eigenvalue embedded in the essential spectrum at $\lambda = 0$.  
    \end{thmlocal}
    The exact spectral conditions established in Theorems~\ref{t: pulled}-\ref{t: pushed} are made precise in~\S\ref{sec:mainresults}, below. Combined with the companion analyses of the full nonlinear dynamics of~\eqref{e: FHN RD} in the pulled~\cite{FHNpulled} and pushed~\cite{FHNPushed} regimes, these spectral conditions are sufficient to establish nonlinear asymptotic stability of these fronts against sufficiently localized perturbations. In particular, the basin of attraction of the pushed fronts includes some initial data supported on a half line, providing the first rigorous confirmation of the marginal stability conjecture for any pattern-forming front; see~\cite{FHNPushed,AHSReview} for further background. 

\paragraph{Outline of paper.} In Section~\ref{sec:mainresults}, we introduce relevant background on spectral theory for traveling waves and give precise statements of our main results together with an overview of the strategy of their proofs. In Section~\ref{sec:existence}, we review geometric aspects of the construction of the pulled and pushed pattern-forming fronts relevant for our analysis. Section~\ref{sec:spectral} is devoted to the spectral analysis of these fronts and contains the proofs of our main results. In Appendix~\ref{app:1}, we prove a technical lemma regarding the asymptotic Morse index of the linearization about a traveling wave.

\paragraph{Acknowledgments.}
The authors gratefully acknolwedge support from the US National Science Foundation through grants NSF-DMS-2510541 (M.A.), NSF-DMS-2238127 (P.C.), and NSF-DMS-2506837  (A.S.). The work of B.~de Rijk is funded by the Deutsche Forschungsgemeinschaft (DFG, German Research Foundation) - Project-ID 491897824 and Project-ID 258734477 - SFB 1173. ChatGPT 6-Astra was used for proofreading the manuscript and finding minor corrections. Claude Opus 5.5 was used in the drafting of schematic figures. There was no other use of AI in the preparation of the manuscript. The authors take complete responsibility for the content of the paper.



\section{Main results} \label{sec:mainresults}

To set the stage for our main results, we first introduce the relevant spectral notions for traveling waves. Let $\u(x,t) = \utw(x-ct)$ be a traveling-wave solution to the FHN system~\eqref{e: FHN RD} with bounded smooth profile function $\utw \colon \R \to \R^2$ and wave speed $c > 0$. Passing to a co-moving frame $\xi = x-ct$, we find that $\utw$ is a stationary solution to
\begin{align}\label{FHN}
\u_t = D\u_{\xi\xi} + c\u_\xi + F(\u).
\end{align}
Linearizing~\eqref{FHN} about $\utw$, we obtain the closed differential operator
\begin{align*}
\El[\utw,c] = D \partial_\xi^2 + c \partial_\xi + F'(\utw),
\end{align*}
acting on $L^2(\R) \times L^2(\R)$ with domain $H^2(\R) \times H^1(\R)$. If $\utw(\xi)$ converges to constant or periodic states as $\xi \to \pm \infty$, then the boundaries of the essential spectrum of $\El[\utw, c]$ coincide with the spectra of these asymptotic states; see~\cite{SSMorse} and references therein. The spectra of the asymptotic states can be shifted through the use of exponential weights. Given $\eta_\pm \geq 0$ with $\eta_- \leq \eta_+$, we fix a positive weight function $\omega_{\eta_-, \eta_+}$, which is nondecreasing and satisfies
\begin{align*}
    \omega_{\eta_-, \eta_+} (\xi) = \begin{cases}
    \re^{\eta_- \xi}, &\xi \leq -1, \\
    \re^{\eta_+ \xi}, &\xi \geq 1. 
    \end{cases}
\end{align*}
Here, we choose a fixed smooth interpolation between the exponential tails. The spectral problem for perturbations $\w$ with $\omega_{\eta_-,\eta_+} \w \in L^2(\R)$ is equivalent to the spectral problem for the conjugate operator
\begin{align*}
\El_{\eta_-,\eta_+}[\utw,c]\u = \omega_{\eta_-,\eta_+} \El[\utw,c] \big(\omega_{\eta_-,\eta_+}^{-1} \u\big)
\end{align*}
acting on $L^2(\R) \times L^2(\R)$ with domain $H^2(\R) \times H^1(\R)$. Here and everywhere after, $\omega_{\eta_-,\eta_+}^{-1}$ denotes the function $\xi \mapsto 1/\omega_{\eta_-,\eta_+}(\xi)$, not the inverse of the function $\xi \mapsto \omega_{\eta_-,\eta_+}(\xi)$. 

The spectrum of a constant asymptotic state, in a given weighted space, can be straightforwardly calculated through the dispersion relation~\eqref{e:def_lin_disp} as outlined in~\S\ref{sec:introduction}. The  spectrum of a periodic asymptotic state is determined as follows. If $\uwt$ is $L$-periodic, then the spectrum of $\El[\uwt,c]$ is characterized by the family of Bloch operators
\begin{align*}
\check{\El}[\uwt,c](\nu) = D (\partial_\xi + \ri\nu)^2 + c (\partial_\xi + \ri\nu) + F'(\uwt)
\end{align*}
for $\nu \in \C$, acting on $L^2(\R/L\Z) \times L^2(\R/L\Z)$ with domain $H^2(\R/L\Z) \times H^1(\R/L\Z)$. In particular, we have
\begin{align*}
\Sigma (\El[\uwt,c]) = \bigcup_{\nu \in [-\frac{\pi}L,\frac{\pi}L)} \Sigma(\check{\El}[\uwt,c](\nu)).
\end{align*}
Translation invariance implies that $\partial_\xi \uwt$ always belongs to the kernel of $\check{\El}[\uwt, c](0)$, and hence $\lambda = 0$ belongs to the spectrum of $\El[\uwt, c]$. Generic spectral stability of the wave train $\uwt$ requires that the spectrum is otherwise stable, that the touching of the imaginary axis at the origin occurs in a quadratic tangency rather than a higher-order degeneracy, and that $\lambda = 0$ is an algebraically simple eigenvalue of $\check{\El}[\uwt, c](0)$. We refer to these conditions as \emph{diffusive spectral stability} for the wave train, as they are sufficient to guarantee nonlinear stability with diffusive decay rates~\cite{SchneiderAbstract, SSSU, JONZ}.

Spectral stability of a pulled front, then, should encode this diffusive stability of the selected wave train, along with marginal pointwise stability in the leading edge, and the absence of unstable point spectrum. Our first theorem provides precisely these conditions for pulled pattern-forming fronts in the FHN system. 

\begin{figure}
    \centering
    \includegraphics[width=1\linewidth]{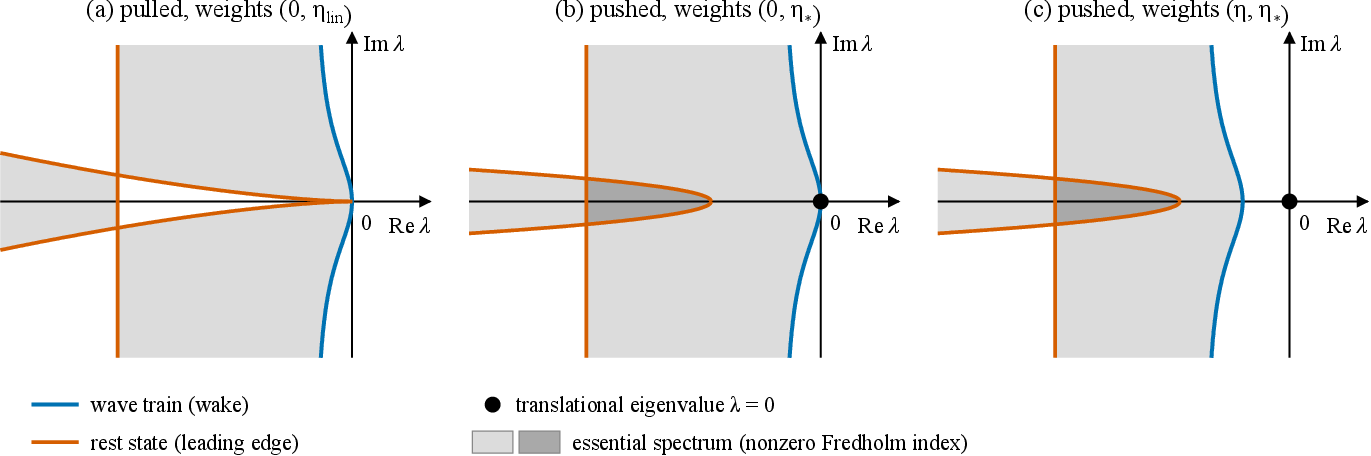}
    \caption{Schematic depiction of the spectra of the weighted linearizations $\El_{\eta_-, \eta_+}[\uwt, c]$ about pulled fronts (a) and pushed fronts (b,c), with the indicated choices of weight parameters $(\eta_-, \eta_+)$. The solid curves denote the boundaries of the essential spectrum, arising from the spectra of the asymptotic states (blue for the selected wave train $\uwt$, orange for the rest state $\u_0$ in the leading edge). The shaded regions make up the rest of the essential spectrum, where the operator is Fredholm with a non-zero index.}
    \label{fig:spectra}
\end{figure}

\begin{thmlocal}[Marginal spectral stability of pulled fronts]\label{t: pulled complete} Fix $(3-\sqrt{5})/6 < a < \frac{1}{2}$ and $0 < \gamma < 4$. For $\eps > 0$ sufficiently small, the pulled pattern-forming front solution $\u(x,t) = \upl(x - \clin t)$ to~\eqref{e: FHN RD}, established in Theorem~\ref{t: existence pulled}, obeys the following spectral stability conditions:
\begin{itemize}
    \item[(i)] \emph{(Diffusive spectral stability of asymptotic wave train $\uwt$).} There exists a constant $\theta > 0$ such that for any $\nu \in [-\frac{\pi}L,\frac{\pi}L)$ we have
    \begin{align*}
        \Re \Sigma(\check{\El}[\uwt,\clin](\nu)) \leq -\theta\nu^2.
    \end{align*}
    Moreover, the only spectrum of $\check{\El}[\uwt,\clin](0)$ on the imaginary axis is the algebraically simple eigenvalue $\lambda = 0$.
    \item[(ii)] \emph{(Marginal spectral stability of asymptotic rest state $\u_0$).} Let $\eta \geq 0$. The spectrum of $\El_{\eta,\eta}[\u_0,\clin]$ is confined to the closed left-half plane if and only if $\eta = \etalin$. Moreover, we have $\Sigma(\El_{\etalin,\etalin}[\u_0,\clin]) \cap \ri \R =\{0\}$.
    \item[(iii)] \emph{(No unstable point spectrum).} The operator $\El_{0,\etalin}[\upl,\clin]$ has no eigenvalues $\lambda \in \C$ with $\Re(\lambda) \geq 0$. Moreover, there is no nontrivial bounded solution $\u$ to the ODE $\El_{0,\etalin}[\upl,\clin] \u = 0$.
\end{itemize}
\end{thmlocal}

See Figure~\ref{fig:spectra}(a) for a schematic depiction of the spectrum of $\El_{0, \etalin}(\upl, \clin)$, as established by Theorem~\ref{t: pulled complete}.

Spectral stability for pushed fronts should encode diffusive spectral stability of the selected wave train in the wake, strict stability of the asymptotic rest state $\u_0$ in an appropriate weighted space, and the presence of a translational eigenvalue at $\lambda = 0$ in this weighted space, with no other point spectrum in the closed right-half plane. Our next main result establishes these conditions for pushed pattern-forming fronts in the FHN system.

\begin{thmlocal}[Marginal spectral stability of pushed fronts]\label{t: pushed complete} Fix $0 < a < \frac{1}{3}$ and $0 < \gamma < 4$. For $\eps > 0$ sufficiently small, the pushed pattern-forming front solution $\u(x,t) = \Ups(x - \cps t)$ to~\eqref{e: FHN RD}, established in Theorem~\ref{t: existence pushed}, obeys the following spectral stability conditions:
\begin{itemize}
    \item[(i)] \emph{(Diffusive spectral stability of asymptotic wave train $\uwt$).} There exists a constant $\theta > 0$ such that for any $\nu \in [-\frac{\pi}L,\frac{\pi}L)$ we have
    \begin{align*}
        \Re \Sigma(\check{\El}[\uwt,\cps](\nu)) \leq -\theta\nu^2.
    \end{align*}
    Moreover, the only spectrum of $\check{\El}[\uwt,\cps](0)$ on the imaginary axis is the algebraically simple eigenvalue $\lambda = 0$.
    \item[(ii)] \emph{(Spectral stability of asymptotic rest state $\u_0$).} There exists $\eta_* \in (0,\etaps)$ such that the spectrum $\Sigma(\El_{\eta_*,\eta_*}[\u_0,\cps])$ is confined to the open left-half plane.
    \item[(iii)] \emph{(Marginally stable point spectrum).} The operator $\El_{0,\eta_*}[\Ups,\cps]$ has no eigenvalues $\lambda \in \C \setminus \{0\}$ with $\Re(\lambda) \geq 0$. Moreover, for all $\eta > 0$ sufficiently small, $0$ is an algebraically simple isolated eigenvalue of $\El_{\eta,\eta_*}[\Ups,\cps]$. The range of the associated spectral projection is spanned by $\omega_{\eta,\eta_*} \Ups'$. 
\end{itemize}
\end{thmlocal}
See Figure~\ref{fig:spectra}(b,c) for a schematic depiction of the spectra of $\El_{0, \eta_*}[\Ups, \cps]$ and $\El_{\eta, \eta_*}[\Ups, \cps]$, respectively, as established by Theorem~\ref{t: pushed complete}. 

The spectral stability conditions established in Theorems~\ref{t: pulled complete} and~\ref{t: pushed complete} are exactly those required by the nonlinear stability analyses of~\cite{FHNpulled} for pulled fronts and~\cite{FHNPushed} for pushed fronts. Together, these results then establish nonlinear stability of these fronts and, in the pushed case, selection from steep initial data, in the full parameter regime considered here.

\subsection{Strategy of proof}\label{sec:strategy}

The spectral properties of the asymptotic wave train $\uwt$ and rest state $\u_0$ have already been established in~\cite{FHNSpectralWT,CarterScheel}, yielding the first two assertions of Theorems~\ref{t: pulled complete} and~\ref{t: pushed complete}. The main task is therefore to analyze the point spectrum of the appropriately weighted linearizations of~\eqref{FHN} about the pulled and pushed pattern-forming fronts. Rescaling arguments and resolvent estimates, similar to those  in~\cite{FHNpulled,FHNSpectralWT}, preclude unstable spectrum of sufficiently large modulus, reducing the analysis to an $\eps$-independent compact set. 

Our goal is thus to identify nontrivial $L^2$-localized solutions $\u$ to the weighted eigenvalue problems $\El_{0,\etalin}[\upl,\clin]\u = \lambda \u$, $\El_{0,\eta_*}[\Ups,\cps]\u = \lambda \u$, and $\El_{\eta,\eta_*}[\Ups,\cps]\u = \lambda \u$ for $\lambda$ in this compact set, where we take 
\begin{align} \label{e:defeta0}
\eta_* := \frac{\cps}{2} \in (0,\etaps),
\end{align}
cf.~\eqref{e:approx_pushed} and~\eqref{e:approx_pushed_2}. To characterize solutions decaying as $\xi \to \pm\infty$, we employ exponential dichotomies for the first-order formulations of these eigenvalue problems. Exploiting the geometry of the pattern-forming fronts and using roughness, extension, and pasting arguments~\cite{COP,BengeldeRijk2025,BDR,BDR2,PAL,Palmer1987}, we construct these exponential dichotomies from those of the eigenvalue problems along the reduced front interface and the asymptotic wave train. Once exponential dichotomies have been established on $(-\infty,0]$ and $[0,\infty)$, nontrivial localized solutions can only exist if the stable subspace of the exponential dichotomy on $[0,\infty)$ has a nontrivial intersection with the unstable subspace of the dichotomy on $(-\infty,0]$ at $\xi = 0$. Such intersections are typically detected by a complex-analytic Wronskian-like function, called the Evans function; see~\cite{KapitulaPromislow,SandstedeReview} and references therein.

We first construct exponential dichotomies and an associated Evans function for $\lambda$ outside a small neighborhood of the origin. We then approximate the Evans function of the full weighted eigenvalue problem by that of a reduced eigenvalue problem along the front interface, which admits a scalar Sturm--Liouville formulation. By monotonicity and localization properties of the front interface, the reduced Evans function has no zeros in the closed right-half plane for pulled invasion, whereas for pushed invasion its only zero is a simple root at the origin. Approximation of the full Evans function by the reduced one therefore excludes unstable eigenvalues away from the origin. In the pushed case, we additionally construct exponential dichotomies and an analytic Evans function near the origin. Approximation by the reduced Evans function then yields a unique simple root by Rouch\'e's theorem. Translational invariance identifies this root as the simple eigenvalue $\lambda=0$. In particular, since $\Ups'$ decays at rate $\etaps > \eta_*$ as $\xi \to \infty$ and remains bounded as $\xi \to -\infty$, we find that $\omega_{\eta,\eta_*}\Ups'$ provides an associated eigenfunction. This completes the proof of the third assertion of Theorem~\ref{t: pushed complete}.

For pulled invasion, the analysis near the origin requires a different approach. At $\lambda=0$, the weighted first-order eigenvalue problem has a double spatial eigenvalue zero at $+\infty$, reflecting the marginal spectral stability of the asymptotic rest state $\u_0$ in the leading edge of the front. Consequently, it does not admit an exponential dichotomy on $[0,\infty)$. In principal, eigenvalues could bifurcate out of the essential spectrum, a phenomenon known as an \emph{edge bifurcation}. Our strategy is to use the exponential dichotomy on $(-\infty,0]$ to reduce the eigenvalue problem to a boundary value problem on $[0,\infty)$. We analyze this problem using a far-field/core decomposition inspired by~\cite{AGspectral,PSInstability}. By showing that the boundary value problem admits only the trivial solution for $\lambda$ in the relevant region near the origin, we complete the proof of the third assertion of Theorem~\ref{t: pulled complete}. An alternative approach to excluding edge bifurcations would be to use a gap lemma in the vein of \cite{gardner1998gap, kapitula1998stability} to extend the Evans function analytically into a neighborhood of the origin on a Riemann surface. 

\subsection{Context and discussion}

The marginal stability conjecture, now established rigorously in several cases~\cite{AveryScheelSelection, AverySelectionRD, FHNPushed}, reduces predicting invasion speeds in nonlinear PDEs to verifying concrete spectral criteria. Most straightforwardly, the present paper verifies these criteria for pattern-forming fronts in the FitzHugh--Nagumo system, thereby completing the nonlinear stability theory for these fronts. 

More broadly, we view the present work as providing a blueprint of strategies to verify these spectral criteria. To our knowledge, there is no previous result in the literature establishing spectral stability of any pattern-forming invasion front which is expected to be selected according to the marginal stability conjecture. It should be possible to establish spectral stability for small-amplitude fronts, using a perturbative approach near a supercritical Turing or Hopf bifurcation, combining the approach of~\cite{raugel1998stability, avery2025front} used near saddle-node, transcritical, or supercritical pitchfork bifurcations with spatial dynamics ideas of~\cite{eckmann1991propagating, sandstede2001structure}. Our work develops alternative tools which work far from the onset of instability, instead exploiting timescale separation to establish spectral stability of large amplitude fronts. The techniques we develop here should be broadly useful for spectral analyses of fronts in systems with multiple time scales.

\section{Overview of existence analysis}\label{sec:existence}
A traveling-wave solution $\u(x,t) = \u_{\mathrm{tw}}(x-ct)$ of the FHN system~\eqref{e: FHN RD} with wave speed $c > 0$ corresponds
to a stationary solution of~\eqref{FHN}. That is, the wave profile $\u_{\mathrm{tw}}$ satisfies the
traveling-wave equation
\begin{align}\label{FHN_stationary}
    0 = D\u_{\xi\xi} + c\u_\xi + F(\u).
\end{align}
We can rewrite~\eqref{FHN_stationary} as the first-order ODE
\begin{align}\label{eq:fast}
\begin{split}
u_\xi &= v,\\
v_\xi &= -cv - f(u) + w,\\
w_\xi &= -\frac{\eps}{c}(u-\gamma w - a).
\end{split}
\end{align}
The asymptotic rest state $\u_0=(a,0)^\top$ in~\eqref{FHN_stationary} corresponds to the fixed point $(u,v,w)=(a,0,0)$ of~\eqref{eq:fast}, while the wave-train solution $\uwt(\xi)$ of~\eqref{FHN_stationary} is represented by a periodic orbit of~\eqref{eq:fast}. Pattern-forming fronts therefore arise as heteroclinic orbits in~\eqref{eq:fast} lying in the intersection of the unstable manifold of one such periodic orbit with the stable manifold of the fixed point $(a,0,0)$. In order to build pulled and pushed pattern-forming fronts, the wave speed $c$ is chosen so that the corresponding heteroclinic orbit admits the appropriate asymptotics and marginal spectral criteria of Theorems~\ref{t: existence pulled}--\ref{t: existence pushed}.

In this section, we provide an overview of the existence results for pulled and pushed pattern-forming fronts in~\eqref{e: FHN RD} based on a geometric singular perturbation (or slow-fast) analysis of the traveling-wave equation~\eqref{eq:fast} in~\cite{CarterScheel}. Moreover, we derive pointwise estimates for the proximity of the solutions to their singular counterparts, which will be needed in the forthcoming spectral stability analysis. 

\subsection{Asymptotic wave trains}\label{sec:wavetrain_geometry}
A stationary wave-train solution $\uwt$ to system~\eqref{FHN} corresponds to an $L_\eps$-periodic solution $\U_{\mathrm{wt},\eps}(\xi) = (u_{\mathrm{wt},\eps},v_{\mathrm{wt},\eps},w_{\mathrm{wt},\eps}(\xi))$ of system~\eqref{eq:fast}. By rescaling $y = \eps \xi$, we obtain the equivalent slow formulation
\begin{align}\label{eq:slow}
\begin{split}
\eps u_y &= v,\\
\eps v_y &= -cv - f(u) + w,\\
w_y &= -\frac{1}{c}(u-\gamma w - a).
\end{split}
\end{align}
Singular periodic orbits can be constructed by concatenating trajectories of the limiting systems obtained by setting $\eps=0$ in each of~\eqref{eq:fast} and~\eqref{eq:slow}. These singular solutions can then be shown to persist for sufficiently small $\eps>0$ using geometric singular perturbation theory and geometric desingularization techniques. Here we provide a brief overview of the geometry of the construction. We refer to~\cite{FHNSpectralWT, CarterScheel} for details.

\subsubsection{Reduced problem}\label{sec:reduced}
Setting $\eps=0$ in the slow formulation~\eqref{eq:slow}, we obtain the reduced problem
\begin{align*}
\begin{split}
0 &= v,\\
0 &= -cv - f(u) + w,\\
w_y &= -\frac{1}{c}(u-\gamma w - a),
\end{split}
\end{align*}
the flow of which is restricted to the critical manifold $\mathcal{M}_0 = \{(u,v,w) \in \R^3 : v = 0, w = f(u)\}$, composed of three normally hyperbolic branches
\begin{align*}
    \mathcal{M}_0^\lr&:=  \{(u,v,w) \in \R^3 : v = 0, w = f(u), u\in(-\infty, u_1)\}\\
    \mathcal{M}_0^\mathrm{m}&:=  \{(u,v,w) \in \R^3 : v = 0, w = f(u), u\in(u_1,\bar{u}_1)\}\\
    \mathcal{M}_0^\rr&:= \{(u,v,w) \in \R^3 : v = 0, w = f(u), u\in(\bar{u}_1,\infty)\}
\end{align*}
and two fold points $(u_1,0,f(u_1))$ and $(\bar{u}_1,0,f(\bar{u}_1))$, where
\begin{align} \label{defu1}
\begin{split}
u_1 &= \frac{1}{3} \left(1 + a - \sqrt{1 - a + a^2}\right) \\
\bar{u}_1 &= \frac{1}{3} \left(1 + a + \sqrt{1 - a + a^2}\right)
\end{split}
\end{align}
denote the locations of the local minimum and maximum of the cubic $f(u)$. We refer to these as the lower and upper folds points, respectively. Away from the fold points, the flow on $\mathcal{M}_0$ is given by
\begin{align}\label{eq:reduced}
\begin{split}
cf'(u) u_y &= \gamma f(u) + a - u.
\end{split}
\end{align}
In particular, for $0<\gamma<4$ and $0<a<\tfrac{1}{2}$, the flow of~\eqref{eq:reduced} points upward on the left branch $\mathcal{M}^\lr_0$ and downward on the right branch $\mathcal{M}^\rr_0$, while the equilibrium $(a,0,0)$ lies on the middle branch $\mathcal{M}_0^\mathrm{m}$ and is attracting under the reduced flow~\eqref{eq:reduced}.  

\subsubsection{Layer problem}\label{sec:layer}
Setting $\eps=0$ in the fast formulation~\eqref{eq:fast}, we obtain the layer problem
\begin{align}\label{eq:layer}
\begin{split}
u_\xi &= v,\\
v_\xi &= -cv - f(u) + w,\\
w_\xi &= 0,
\end{split}
\end{align}
which consists of a family of planar ODEs in the variables $(u,v)$ parameterized by $w$. We focus on the behavior of this system in the cases $w=f(u_1)$ and $w=f(\bar{u}_1)$, corresponding to the layers containing the fold points.

When $w=f(u_1)$,~\eqref{eq:layer} admits a fixed point at $(u_1,0,f(u_1))$, corresponding to the lower fold point, and a second fixed point at $(u_2,0,f(u_1))$ of saddle type in the $(u,v)$-subsystem, where 
\begin{align}
    u_2 = \frac{1}{3} \left(1 + a + 2\sqrt{1 - a + a^2}\right).
\end{align}
The corresponding planar $(u,v)$-subsystem is a Fisher--KPP-type equation so that~\eqref{eq:layer} admits, for values of $c> c_*(a)$, where $c_*(a)$ is as in~\eqref{eq:cstardef}, a traveling-front solution $\U_\f(\xi) = (u_\f(\xi),v_\f(\xi),f(u_1))$, where $u_\f(\xi)$ is monotonically decreasing. This front solution arises as a heteroclinic connection departing the saddle-type fixed point $(u_2,0,f(u_1))$ and approaching the fold point $(u_1,0,f(u_1))$ with algebraic decay along a center manifold associated with the zero eigenvalue in the linearization of the $(u,v)$-subsystem of~\eqref{eq:layer} at the fold point~\cite{AronsonWeinberger,CarterScheel}.

By symmetry, for $w=f(\bar{u}_1)$ the system~\eqref{eq:layer} again admits two fixed points, one at $(\bar{u}_1,0,f(\bar{u}_1))$, corresponding to the upper fold point, and a second fixed point of saddle type in the $(u,v)$-subsystem, where 
\begin{align}
\bar{u}_2 = \frac{1}{3} \left(1 + a - 2\sqrt{1 - a + a^2}\right).
\end{align}
For $c>c_*(a)$, there similarly exists a traveling-back solution $\U_\bb(\xi) = (u_\bb(\xi),v_\bb(\xi),f(\bar{u}_1))$, where $u_{\bb}(\xi)$ is monotonically increasing, arising as a heteroclinic connection departing the saddle-type fixed point $(\bar{u}_2,0,f(\bar{u}_1))$ and approaching the fold point $(\bar{u}_1,0,f(\bar{u}_1))$~\cite{AronsonWeinberger,CarterScheel} with algebraic decay along a center manifold.

The front and back solution for $w=f(u_1), f(\bar{u}_1)$, respectively, thus satisfy the following pointwise estimates.

\begin{prop}[Asymptotics of front and back]  \label{prop:frontback} 
Let $0 < a < \frac12$ and take $c > c_*(a)$. Then, there exist constants $C, \upsilon,\varpi > 0$ such that 
\begin{align*}
\left|u_{\f}(\xi) - u_2\right|, \left|u_{\bb}(\xi) - \bar{u}_2\right| &\leq C\re^{\upsilon \xi}, && \xi \leq 0,\\
\left|u_{\f}(\xi) - u_1 - \frac{\varpi}{1+\xi} \right|, \left|u_{\bb}(\xi) - \bar{u}_1 + \frac{\varpi}{1+\xi}\right| &\leq C\frac{\log(2+\xi)}{1+\xi^2}, && \xi \geq 0.
\end{align*}
In addition, $u_{\f}$ is monotonically decreasing and $u_{\bb}$ is monotonically increasing. 
\end{prop}

\subsubsection{Construction of traveling wave trains}
\begin{figure}
\centering
\includegraphics[width=0.5\linewidth]{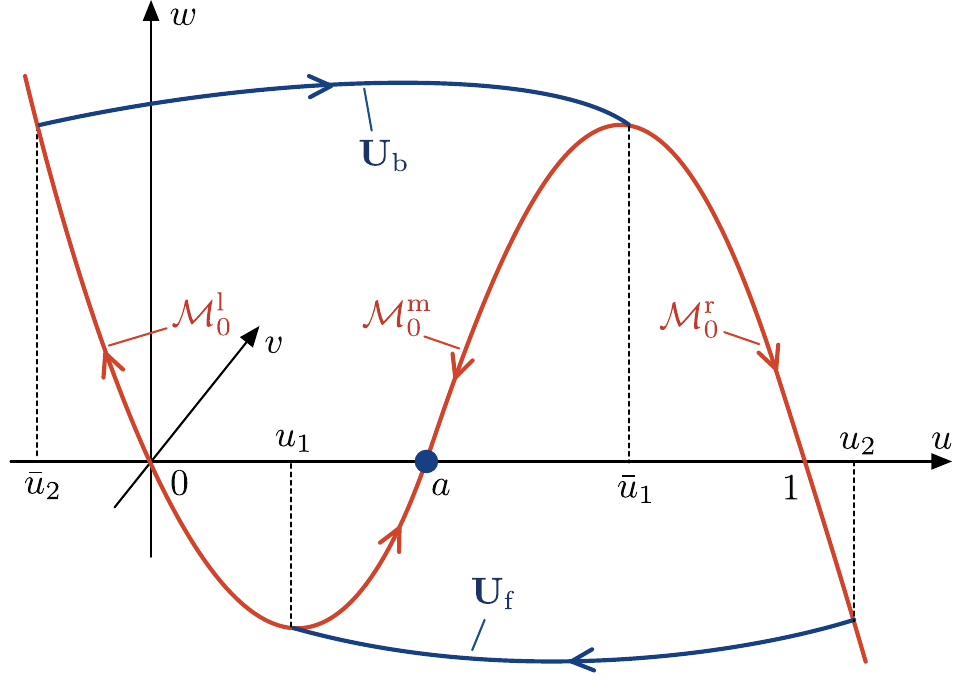}
\caption{Shown is the singular periodic orbit $\Gamma_{\mathrm{wt},0}$ formed by concatenating segments of the branches $\mathcal{M}^\mathrm{l,r}_0$ of the critical manifold $\mathcal{M}_0$ with the fast front and back solutions $\U_\f$ and $\U_\bb$. }
\label{fig:PO_nonhyp}
\end{figure}

Using the reduced and layer problems of~\S\ref{sec:reduced}--\ref{sec:layer}, we can build a singular periodic orbit $\Gamma_{\mathrm{wt},0}$ for each $c>c_*(a)$ by concatenating the singular front and back solutions $\U_\f$ and $\U_\bb$ with the portion of the critical manifold $\mathcal{M}_0^\lr$ for $u\in(\bar{u}_2,u_1)$ and the portion of the critical manifold $\mathcal{M}_0^\rr$ for $u\in(\bar{u}_1,u_2)$, corresponding to a singular phase wave train; see Figure~\ref{fig:PO_nonhyp}. We can determine the (slow) time $\ell_\lr, \ell_\rr$, spent along each branch $\mathcal{M}_0^\lr$, $\mathcal{M}_0^\rr$, respectively, by integrating~\eqref{eq:reduced} and defining 
\begin{align} \label{periodexpr}
\ell_\lr &=  \int_{u_1}^{\bar{u}_2} \frac{-cf'(u)}{u - \gamma f(u) - a} \de u, \qquad \ell_\rr = \int_{\bar{u}_1}^{u_2} \frac{-cf'(u)}{u - \gamma f(u) - a} \de u.\end{align}

Using standard results of geometric singular perturbation theory combined with blow-up desingularization techniques to treat the flow near the nonhyperbolic fold points, one can show that, for each fixed $c>c_*(a)$, the singular periodic orbit $\Gamma_{\mathrm{wt},0}$ persists for all sufficiently small $\eps>0$; see~\cite[Proposition 4.3]{CarterScheel}. Furthermore, we have the following pointwise estimates.
\begin{prop}[{Geometry of wave train; \cite[Proposition 2.2]{FHNSpectralWT}}]\label{prop:pointwise wave train}
Let $0 < a < \frac12$. Fix $c > c_*(a)$ and $0 < \gamma < 4$. Then, there exists $C> 0$ such that, provided $0 < \eps \ll 1$, there exists an $L_\eps$-periodic solution $\U_{\mathrm{wt},\eps}:= (u_{\mathrm{wt},\eps},u_{\mathrm{wt},\eps}',w_{\mathrm{wt},\eps})(\xi)$ of~\eqref{eq:fast} with period $L_\eps = L_{\rr,\eps} + L_{\lr,\eps}$, where $L_{\rr,\eps}, L_{\lr,\eps} > 0$ satisfy
\begin{align} \label{period}
 |\eps L_{\rr,\eps} - \ell_\rr|, |\eps L_{\lr,\eps} - \ell_\lr| \leq C\eps^{\frac{1}{3}}. 
\end{align}
In particular, $\uwt(\xi) = (u_{\mathrm{wt},\eps}(\xi),w_{\mathrm{wt},\eps}(\xi))^\top$ is an $L_\eps$-periodic wave-train solution of~\eqref{FHN} with wave speed $c$.
Moreover, there exists a continuous map $\delta_0 \colon [0,\infty) \to [0,\infty)$ with $\delta_0(0) = 0$ such that, provided $0 < \eps \ll \nu \ll 1$, the following pointwise estimates hold:
\begin{align} \label{pointwise:front/back}
\begin{split}
\left|\U_{\mathrm{wt},\eps}(L_{\lr,\eps} + \xi) - \U_{\mathrm{b}}(\xi)\right|, \left|\U_{\mathrm{wt},\eps}(\xi) - \U_{\mathrm{f}}(\xi)\right| &\leq \delta_0(\nu),  
\qquad \xi \in \left[-\frac{1}{\nu},\frac{1}{\nu}\right],\\
d\big(\U_{\mathrm{wt},\eps}(\xi),\mathcal{M}_0^\lr\big) &\leq \delta_0(\nu), \qquad \xi \in \left[\frac{1}{\nu},L_{\lr,\eps}-\frac{1}{\nu}\right], \\
d\big(\U_{\mathrm{wt},\eps}(\xi),\mathcal{M}_0^\rr\big) &\leq \delta_0(\nu), \qquad \xi \in \left[L_{\lr,\eps} + \frac{1}{\nu},L_{\eps}-\frac{1}{\nu}\right].
\end{split}
\end{align} 
\end{prop}

\subsection{Pattern-forming fronts} \label{sec:exist_PFF}

Traveling waves corresponding to pattern-forming fronts can be constructed by adopting a similar approach as in the construction of wave trains. A pattern-forming front manifests as a heteroclinic orbit between a periodic wave train and the equilibrium state $(a,0,0)$. We recall from~\S\ref{sec:wavetrain_geometry} that~\eqref{eq:fast} admits a family of periodic orbits corresponding to phase wave trains, parameterized by their wave speed $c>c_*(a)$. Following the strategy in~\S\ref{sec:wavetrain_geometry}, we build singular pattern-forming fronts as heteroclinic orbits between one periodic orbit in this family and the fixed point $(a,0,0)$. In this subsection, we review the relevant geometry. We refer to~\cite[\S3]{CarterScheel} for additional details.

\subsubsection{Layer analysis of singular pulled and pushed fronts}
For $0<a<\tfrac{1}{2}$, the fixed point $(a,0,0)$ lies on the normally attracting middle branch $\mathcal{M}^\mathrm{m}_0$ of the critical manifold on which it is stable as a fixed point of the reduced flow~\eqref{eq:reduced}. In the layer problem~\eqref{eq:layer} for $w=0$, there exist families of fast fronts, parameterized by the wave speed $c$, which connect the left and right saddle-type branches $\mathcal{M}^\lr_0,\mathcal{M}^\rr_0$ to the equilibrium $(a,0,0)$ on $\mathcal{M}^\mathrm{m}_0$. To identify candidate pulled fronts in the singular limit, we impose the pinched double root condition~\eqref{eq:lin_disp_rel_expansion}, while for pushed fronts, we impose the strong exponential decay condition~\eqref{eq:asymp_est_front} by requiring the fast front to approach $(a,0,0)$ along its unique strong stable manifold. We briefly summarize the relevant results from~\cite{CarterScheel}. 

In the case of pulled invasion, the pinched double root condition occurs for $c=2\sqrt{a(1-a)}$. Fixing $c=2\sqrt{a(1-a)}$, we find that, for each $0<a<\tfrac{1}{2}$, there exists a fast heteroclinic front solution of~\eqref{eq:layer} connecting the equilibrium $(0,0,0)$ on $\mathcal{M}^\lr_0$ to $(a,0,0)$, while for each $(3-\sqrt6)/\sqrt6<a<\tfrac{1}{2}$, there exists a fast heteroclinic front solution of~\eqref{eq:layer} connecting the equilibrium $(1,0,0)$ on $\mathcal{M}^\rr_0$ to $(a,0,0)$.  As we are interested in pattern-forming fronts which correspond to invading phase wave trains, we consider pulled fronts with speeds $c=2\sqrt{a(1-a)}>c_*(a)$, which restricts our attention to the interval $(3-\sqrt5)/6<a<\tfrac{1}{2}$, on which both fronts exist. We denote the corresponding fronts by $\U_{\mathrm{fr},0}(\xi) = (u_{\mathrm{fr},0}(\xi),v_{\mathrm{fr},0}(\xi),0)$, where $\U_{\mathrm{fr},0}$ connects $\U_* := (u_*,0,0)$ to $\U_0 := (a,0,0)$, where $u_* \in \{0,1\}$. The asymptotics of the fronts are described by the following result (see, for instance,~\cite[\S4]{AronsonWeinberger} or~\cite[Appendix A]{KellerSegelAHS} in the context of the Fisher KPP equation).

\begin{prop}[Interface of pulled front] \label{prop:frontinterface_pulled} 
Let $(3-\sqrt{5})/6 < a < \frac12$, $c = 2\sqrt{a(1-a)}$, and $\gamma \in (0,4)$. Set $\etalin^0 = \sqrt{a(1-a)}$. The front $u_{\mathrm{fr},0}$ is monotone and there exist constants $C,\upsilon > 0$ and vectors $\U_1 \in \R^3 \setminus \{0\}$ and $\U_2 \in \R^3$ such that
    \begin{align*}
        \left|\U_{\mathrm{fr},0}(\xi) - \U_0 - (\U_1 \xi + \U_2)\re^{-\etalin^0 \xi }\right| &\leq C\re^{-(\etalin^0 + \upsilon) \xi }, & & \xi \geq 0,\\
        \left|\U_{\mathrm{fr},0}(\xi) - \U_*\right| &\leq C\re^{\upsilon \xi }, & & \xi \leq 0.
    \end{align*}
\end{prop}

In the case of pushed invasion, we search for heteroclinic orbits in~\eqref{eq:layer} which approach $(a,0,0)$ along its strong stable manifold. It was shown in~\cite[\S3.2]{CarterScheel} that there exists such a heteroclinic orbit connecting $(1,0,0)$ with the strong stable manifold of $(a,0,0)$ if and only if $0<a<\tfrac{1}{3}$ and $c=(1+a)/\sqrt{2}$, and that no such fronts exist which connect $(0,0,0)$ with the strong stable manifold of $(a,0,0)$ for any $0<a<\tfrac{1}{2}$. We note that the corresponding speed $c=(1+a)/\sqrt{2}$ satisfies $c>c_*(a)$ for each $0<a<\tfrac{1}{3}$. We again denote the corresponding front by $\U_{\mathrm{fr},0}(\xi) = (u_{\mathrm{fr},0}(\xi),v_{\mathrm{fr},0}(\xi),0)$, where $\U_{\mathrm{fr},0}$ connects $\U_* := (u_*,0,0)$ to $\U_0 := (a,0,0)$, where $u_* =1$. The asymptotics of the front are characterized in the following result.

\begin{prop}[Interface of pushed front] \label{prop:frontinterface_pushed} 
Let $0 < a < \frac13$, $c = (1+a)/\sqrt{2}$, and $\gamma \in (0,4)$. Set $\etaps^0 = (1-a)/\sqrt{2}$. The front $u_{\mathrm{fr},0}$ is monotone and there exist constants $C,\upsilon > 0$  such that
    \begin{align*}
        \left|\U_{\mathrm{fr},0}(\xi) - \U_0\right| &\leq C\re^{-\etaps^0 \xi }, & & \xi \geq 0,\\
        \left|\U_{\mathrm{fr},0}(\xi) - \U_*\right| &\leq C\re^{\upsilon \xi }, & & \xi \leq 0.
    \end{align*}
\end{prop}

\subsubsection{Construction of pulled and pushed pattern-forming fronts}

\begin{figure}
\centering
\includegraphics[width=0.45\linewidth]{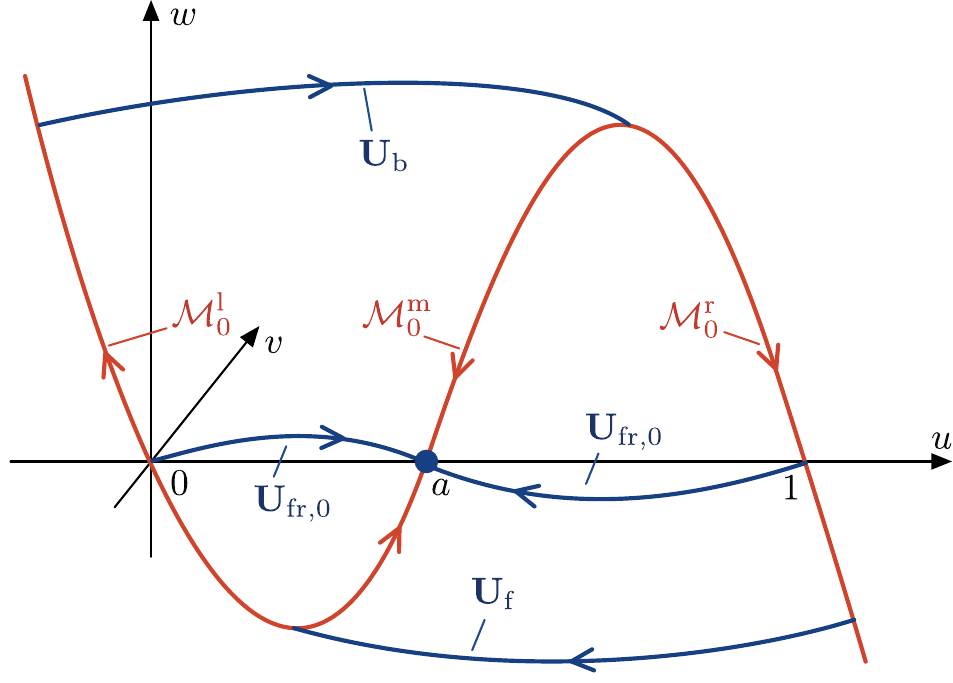}
\hspace{0.05\linewidth}
\includegraphics[width=0.45\linewidth]{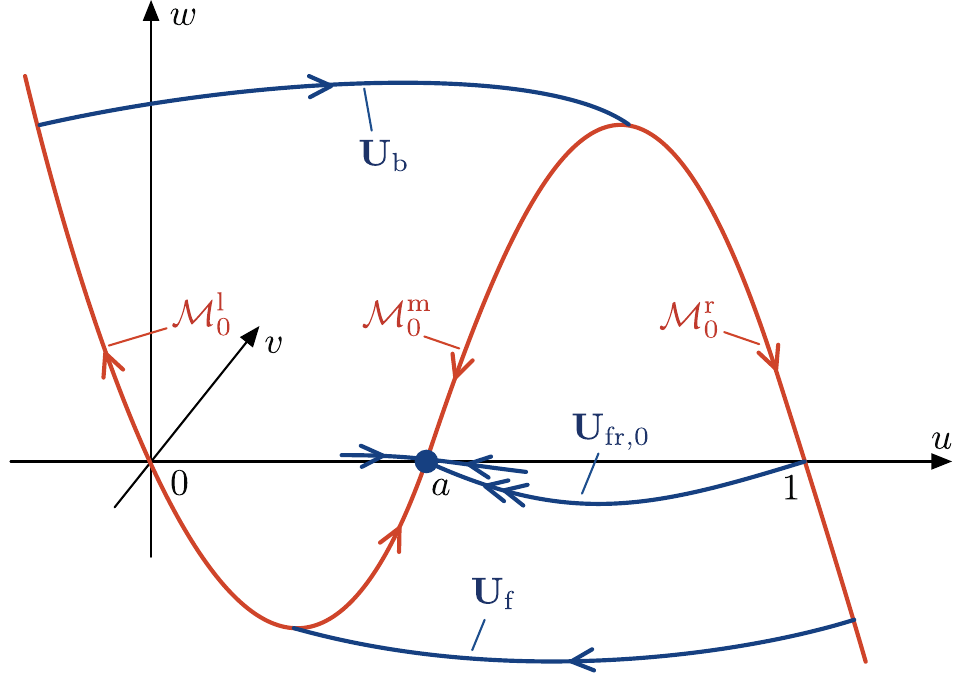}
\caption{Shown are singular pattern-forming fronts in the case of pulled invasion (left) and pushed invasion (right). }
\label{fig:singularfronts}
\end{figure}

We construct a singular pattern-forming front by appending the fast heteroclinic $\U_{\mathrm{fr},0}$ to the singular phase wave train $\U_{\mathrm{wt},0}$ (see Figure~\ref{fig:PO_nonhyp}) for $a\in((3-\sqrt{5})/6,\frac12)$ and $c=2\sqrt{a(1-a)}$ in the case of pulled invasion, and for $a\in (0,\frac13)$ and $c=(1+a)/\sqrt{2}$ in the case of pushed invasion; see Figure~\ref{fig:singularfronts}. For later reference, we set $I_\mathrm{fr} := \big((3-\sqrt{5})/6,\frac{1}{2}\big)$ in the case of pulled invasion, and $I_{\mathrm{fr}} := (0,\frac13)$ in the case of pushed invasion.

For sufficiently small $\eps>0$, the pulled and pushed pattern-forming front solutions $\upl$ and $\Ups$ of Theorems~\ref{t: existence pulled}--\ref{t: existence pushed} are obtained as heteroclinic orbits $\U_{\mathrm{fr},\eps}(\xi)$ of~\eqref{eq:fast} lying in the intersection of the unstable manifold of the periodic phase wave train $\U_{\mathrm{wt},\eps}$ and the stable manifold of the equilibrium $(a,0,0)$, with speed $c = c_{\mathrm{fr},\eps}$, where $c_{\mathrm{fr},\eps} := \clin$ in case of pulled invasion and $c_{\mathrm{fr},\eps} := \cps$ in case of pushed invasion. In the singular limit, we have that $c_{\mathrm{fr},0} := 2\sqrt{a(1-a)}$ for pulled fronts, while $c_{\mathrm{fr},0} := (1+a)/\sqrt{2}$ in the case of pushed fronts. The persistence of these heteroclinic connections 
from the singular limit was obtained in~\cite{CarterScheel} using geometric singular perturbation theory. Here, the wave speed was determined in the pulled case by solving the $\eps$-dependent pinched double root condition, and in the pushed case by solving for the intersection of the unstable manifold of the periodic orbit $\U_{\mathrm{wt}}$ with the strong stable manifold of $(a,0,0)$ using Melnikov theory. We refer to~\cite[\S4.5-4.6]{CarterScheel} for the details.

In the forthcoming spectral stability analysis, we require additional pointwise estimates on the proximity of the pattern-forming front $\U_{\mathrm{fr},\eps}(\xi)$ to the fast front $\U_{\mathrm{fr},0}$ ahead of the interface, and its proximity to (an appropriate translate of) the wave train $\U_{\mathrm{wt},\eps}$ behind the interface. 

\begin{prop}[Geometry of pattern-forming front] \label{prop:pointwise_estimates}
Let $a \in I_{\mathrm{fr}}$, $c = c_{\mathrm{fr},\eps}$, and $\gamma \in (0,4)$. There exist constants $C,\nu > 0$ and $\ell_0 \in (0,\ell_{\lr}+\ell_{\rr}) \setminus \{\ell_{\lr}\}$ such that for all sufficiently small $\eps>0$, there exists a translate $T_\eps > 0$, satisfying
\begin{align} \label{e:takeoffest0}
|\eps T_\eps - \ell_0| \leq C\eps^{\frac13},
\end{align}
such that we have the pointwise estimates
\begin{align}\label{eq:est_R+}
\left|\U_{\mathrm{fr},\eps}(\xi) - \U_{\mathrm{fr},0}(\xi)\right| &\leq C \eps |\log(\eps)|, & & \xi \in [-\tau_{\nu,\eps}, \infty),\\ \label{eq:est_R-}
\left|\U_{\mathrm{fr},\eps}(\xi) - \U_{\mathrm{wt},\eps}(\xi + T_\eps)\right| &\leq C \eps, & & \xi \in (-\infty, -\tau_{\nu,\eps}],
\end{align}
where $\tau_{\nu,\eps} := -\frac{1}{\nu} \log(\eps)$.
\end{prop}
\begin{proof}
Throughout the proof, $C>0$ denotes a generic constant which is independent of $\eps$ and $\xi$.

To prove estimate~\eqref{eq:est_R+}, we note that, provided $0 < \eps \ll 1$, we have the following uniform estimate
\begin{align}
\left|\U_{\mathrm{fr},\eps}(\xi) - \U_{\mathrm{fr},0}(\xi) \right| &\leq C \eps
\end{align}
for $\xi\in[0,\infty)$, which follows directly from the geometric singular perturbation construction of the pattern-forming front~\cite[\S4.5-4.6]{CarterScheel}. To extend the estimate to all $\xi\in [-\tau_{\nu,\eps}, 0]$, we use corner-type estimates~\cite[Theorem 4.5]{PBR}, yielding~\eqref{eq:est_R+}. 
 
We now proceed with the estimate~\eqref{eq:est_R-} concerning the proximity of the pattern-forming front to the wave train in the wake. We focus on the case where the fast front $\U_{\mathrm{fr},0}$ connects $(1,0,0)$ to $(a,0,0)$ in the singular limit; the situation where $\U_{\mathrm{fr},0}$ connects $(0,0,0)$ to $(a,0,0)$ -- which occurs only in the case of pulled fronts -- can be treated similarly. 
 
 We denote by $\Gamma_{\mathrm{wt},\eps}$ the periodic orbit $\left\{\U_{\mathrm{wt},\eps}(\xi), \xi\in[0,L_\eps)\right\}$ as a geometric object, and we denote its unstable manifold by $\mathcal{W}^\mathrm{u}(\Gamma_{\mathrm{wt},\eps})$. In order to obtain the estimate~\eqref{eq:est_R-} uniformly on the interval $\xi \in (-\infty, -\tau_{\nu,\eps}]$, we need to determine an appropriate translate of the wave train. That is, we must determine the asymptotic phase of the pattern-forming front $\U_{\mathrm{fr},\eps}(\xi)$ within the unstable manifold $\mathcal{W}^\mathrm{u}(\Gamma_{\mathrm{wt},\eps})$. For any $\delta>0$ there exists by~\cite[Proposition~4.7]{CarterScheel} constants $\Delta, \eta>0$ such that the orbit $\Gamma_{\mathrm{wt},\eps}$ is $\mathcal{O}(\re^{-\eta/\eps})$-close to $\mathcal{M}^\mathrm{r}_\eps$ in the $C^1$ topology and the manifold $\mathcal{W}^\mathrm{u}(\Gamma_{\mathrm{wt},\eps})$ is $\mathcal{O}(\re^{-\eta/\eps})$-close to $\mathcal{W}^\mathrm{u}(\mathcal{M}^\mathrm{r}_\eps)$ in the $C^1$ topology in the neighborhood 
\begin{align}
\mathcal{U}^\mathrm{r}:=\left\{ \U=(u,v,w)^\top: d(\U,\mathcal{M}^\mathrm{r}_\eps)<\Delta, f(u_1)+\delta<w<f(\bar{u}_1)-\delta\right\}.
\end{align}
Similar estimates hold in an analogous neighborhood $\mathcal{U}^\mathrm{l}$ with respect to the manifolds $\mathcal{W}^\mathrm{u}(\mathcal{M}^\lr_\eps)$ and $\mathcal{M}^\mathrm{l}_\eps$. Here $\mathcal{M}^\lr_\eps, \mathcal{M}^\rr_\eps$ and $\mathcal{W}^{\mathrm{u}/\mathrm{s}}(\mathcal{M}^\lr_\eps), \mathcal{W}^{\mathrm{u}/\mathrm{s}}(\mathcal{M}^\rr_\eps)$ denote perturbations of the critical manifolds $\mathcal{M}^\lr_0,\mathcal{M}^\rr_0$ which are normally hyperbolic away from the fold points. 

The neighborhoods $\mathcal{U}^\mathrm{r}, \mathcal{U}^\mathrm{l}$ define Fenichel neighborhoods of $\mathcal{M}^\mathrm{r}_\eps, \mathcal{M}^\mathrm{l}_\eps$, respectively, and the above estimates allow us to describe the flow on $\mathcal{W}^\mathrm{u}(\Gamma_{\mathrm{wt},\eps})$ within these neighborhoods. In particular, within $\mathcal{U}^\mathrm{r}$ the flow on the invariant manifold $\mathcal{W}^\mathrm{u}(\Gamma_{\mathrm{wt},\eps})$ admits a Fenichel fibering, with base points lying on $\Gamma_{\mathrm{wt},\eps}$. However, this foliation does not necessarily match the (global) foliation of unstable fibers of $\mathcal{W}^\mathrm{u}(\Gamma_{\mathrm{wt},\eps})$ which determine the asymptotic phase of orbits within $\mathcal{W}^\mathrm{u}(\Gamma_{\mathrm{wt},\eps})$. 

However, we can use the Fenichel fibering to determine the asymptotic phase of the pattern-forming front $\U_{\mathrm{fr},\eps}(\xi)$ as follows. Noting the exponential convergence of the fast front $\mathbf{U}_{\mathrm{fr},0}(\xi)$ to $\mathcal{M}^\mathrm{r}_0$ as $\xi \to -\infty$, we can ensure, provided $0 < \eps \ll \nu \ll 1$, that $\U_{\mathrm{fr},\eps}(\xi)$ is within $\mathcal{O}(\eps)$ of $\mathcal{M}^\mathrm{r}_\eps$ at $\xi=-\tau_{\nu,\eps}$. In particular $\U_{\mathrm{fr},\eps}(-\tau_{\nu,\eps})$ lies within $\mathcal{U}^\mathrm{r}$ and in particular lies on a (Fenichel) fiber of a point $p_0\in \Gamma_{\mathrm{wt},\eps}$. We denote by $\mathbf{U}^0_{\mathrm{wt},\eps}(\xi)$ the translate of $\mathbf{U}_{\mathrm{wt},\eps}(\xi)$ which satisfies $\mathbf{U}^0_{\mathrm{wt},\eps}(-\tau_{\nu,\eps})=p_0$.

We begin by determining an estimate on the interval $I_1=[-\tau_{\nu,\eps}-L_\eps, -\tau_{\nu,\eps}]$, along one period of the orbit $\Gamma_{\mathrm{wt},\eps}$. We split this interval into several subintervals. 
 \begin{align*}
 I_{1,1}&=[-\tau_{\nu,\eps}-L_{1,\eps}, -\tau_{\nu,\eps}]\\
 I_{1,2}&=[-\tau_{\nu,\eps}-L_{2,\eps}, -\tau_{\nu,\eps}-L_{1,\eps}]\\
  I_{1,3}&=[-\tau_{\nu,\eps}-L_{3,\eps}, -\tau_{\nu,\eps}-L_{2,\eps}]\\
   I_{1,4}&=[-\tau_{\nu,\eps}-L_{4,\eps}, -\tau_{\nu,\eps}-L_{3,\eps}]\\
    I_{1,5}&=[-\tau_{\nu,\eps}-L_{\eps}, -\tau_{\nu,\eps}-L_{4,\eps}]
 \end{align*}
 Here $-\tau_{\nu,\eps}-L_{1,\eps}$ denotes the $\xi$-value at which $\mathbf{U}^0_{\mathrm{wt},\eps}(\xi)$ exits $\mathcal{U}^\mathrm{r}$ under the reverse flow of the traveling wave ODE~\eqref{eq:fast}, $-\tau_{\nu,\eps}-L_{2,\eps}$ denotes the $\xi$-value at which $\mathbf{U}^0_{\mathrm{wt},\eps}(\xi)$ enters $\mathcal{U}^\mathrm{l}$, $-\tau_{\nu,\eps}-L_{3,\eps}$ denotes the $\xi$-value at which $\mathbf{U}^0_{\mathrm{wt},\eps}(\xi)$ exits $\mathcal{U}^\mathrm{l}$, and $-\tau_{\nu,\eps}-L_{4,\eps}$ denotes the $\xi$-value at which $\mathbf{U}^0_{\mathrm{wt},\eps}(\xi)$ reenters $\mathcal{U}^\mathrm{r}$. Note that for any $\delta_L>0$, by choosing $\delta > 0$ sufficiently small, we can ensure that the lengths $|L_{2,\eps}-L_{1,\eps}|, |L_{4,\eps}-L_{3,\eps}|$ of the intervals $  I_{1,2},  I_{1,4}$ satisfy $\eps|L_{2,\eps}-L_{1,\eps}|, \eps|L_{4,\eps}-L_{3,\eps}|<\delta_L\ll \eps|L_{1,\eps}|$. That is, the time spent by $\mathbf{U}^0_{\mathrm{wt},\eps}(\xi)$ \emph{outside} of the Fenichel neighborhoods $\mathcal{U}^\mathrm{r}, \mathcal{U}^\mathrm{l}$ can be made arbitrarily small with respect to the initial time spent inside $\mathcal{U}^\mathrm{r}$ on the interval $I_{1,1}$.
 
 On the interval $I_{1,1}$, within $\mathcal{U}^\mathrm{r}$, the front $\U_{\mathrm{fr},\eps}(\xi)$ contracts exponentially in reverse time to its corresponding basepoint solution $\mathbf{U}^0_{\mathrm{wt},\eps}(\xi)$. In particular, there exist $C,q>0$ independent of $\delta, \delta_L, \eps$, and $\Delta$ such that 
 \begin{align}
g_{1,1}:= \left|\U_{\mathrm{fr},\eps}(-\tau_{\nu,\eps}-L_{1,\eps})- \mathbf{U}^0_{\mathrm{wt},\eps}(-\tau_{\nu,\eps}-L_{1,\eps})\right|\leq C\re^{-q/\eps}.
 \end{align}
 For any sufficiently small $\eta>0$, by choosing $\delta_L>0$ sufficiently small and using a Gronwall-type estimate, over the interval $ I_{1,2}$ we can ensure that 
  \begin{align}\label{eq:est_I2}
g_{1,2}:= \left|\U_{\mathrm{fr},\eps}(-\tau_{\nu,\eps}-L_{2,\eps})- \mathbf{U}^0_{\mathrm{wt},\eps}(-\tau_{\nu,\eps}-L_{2,\eps})\right|\leq |g_{1,1}|C\re^{\eta/\eps}\leq C\re^{-(q-\eta)/\eps}.
 \end{align}
On the interval $I_{1,3}$ the orbit $\mathbf{U}^0_{\mathrm{wt},\eps}(\xi)$ lies within the Fenichel neighborhood $\mathcal{U}^\mathrm{l}$, in which $\mathcal{W}^\mathrm{u}(\Gamma_{\mathrm{wt},\eps})$ admits a Fenichel fibering. However, the front $\U_{\mathrm{fr},\eps}(\xi)$ may lie on a different fiber than $\mathbf{U}^0_{\mathrm{wt},\eps}(\xi)$ in this neighborhood, and thus may be exponentially contracted to a different base point along $\Gamma_{\mathrm{wt},\eps}$. But, due to the estimate~\eqref{eq:est_I2}, the base points of these fibers are $\smash{\mathcal{O}(\re^{-(q-\eta)/\eps})}$ close together, and we have that
  \begin{align}
g_{1,3}:= \left|\U_{\mathrm{fr},\eps}(-\tau_{\nu,\eps}-L_{3,\eps})- \mathbf{U}^0_{\mathrm{wt},\eps}(-\tau_{\nu,\eps}-L_{3,\eps})\right|\leq C\re^{-(q-2\eta)/\eps}.
 \end{align}
 By nearly identical arguments we obtain the following estimates along $I_{1,4}$  and $I_{1,5}$ 
   \begin{align*}
g_{1,4}&:= \left|\U_{\mathrm{fr},\eps}(-\tau_{\nu,\eps}-L_{4,\eps})- \mathbf{U}^0_{\mathrm{wt},\eps}(-\tau_{\nu,\eps}-L_{4,\eps})\right|\leq C\re^{-(q-3\eta)/\eps}\\
g_{1,5}&:= \left|\U_{\mathrm{fr},\eps}(-\tau_{\nu,\eps}-L_{\eps})- \mathbf{U}^0_{\mathrm{wt},\eps}(-\tau_{\nu,\eps}-L_{\eps})\right|\leq C\re^{-(q-4\eta)/\eps}.
 \end{align*}
 Therefore, after one period, $\U_{\mathrm{fr},\eps}$ is exponentially close to $\mathbf{U}^0_{\mathrm{wt},\eps}$, and remains within an $\mathcal{O}(\eps)$-neighborhood of $\mathbf{U}^0_{\mathrm{wt},\eps}$ along the entirety of $I_1$. However, after one period, $\U_{\mathrm{fr},\eps}$ may lie on a different fiber than $\mathbf{U}^0_{\mathrm{wt},\eps}$ in the neighborhood $\mathcal{U}^\mathrm{r}$. Therefore, over each additional period, $\U_{\mathrm{fr},\eps}$ and $\mathbf{U}^0_{\mathrm{wt},\eps}$ may continue to drift apart slowly until the initial $\smash{\mathcal{O}(\re^{-q/\eps})}$-contraction is overcome and the two orbits are out of phase.
 
 To rectify this, we note that by the $\mathcal{O}(\re^{-(q-4\eta)/\eps})$ proximity of $\U_{\mathrm{fr},\eps}$ and $\mathbf{U}^0_{\mathrm{wt},\eps}$ at $\xi=-\tau_{\nu,\eps}-L_\eps$, $\U_{\mathrm{fr},\eps}$ may lie on a different Fenichel fiber than $\mathbf{U}^0_{\mathrm{wt},\eps}$, but the corresponding base points are $\smash{\mathcal{O}(\re^{-(q-4\eta)/\eps})}$-close. In particular, $\U_{\mathrm{fr},\eps}(-\tau_{\nu,\eps}-L_\eps)$ lies on the Fenichel fiber of a point $p_1\in \Gamma_{\mathrm{wt},\eps}$, and we denote by $\mathbf{U}^1_{\mathrm{wt},\eps}(\xi)$ the translate of the wave train which satisfies $\mathbf{U}^1_{\mathrm{wt},\eps}(-\tau_{\nu,\eps})=p_1$. We have that
 \begin{align}
\left|\U_{\mathrm{fr},\eps}(-\tau_{\nu,\eps}-L_{\eps})- \mathbf{U}^1_{\mathrm{wt},\eps}(-\tau_{\nu,\eps})\right|, \left|\mathbf{U}^0_{\mathrm{wt},\eps}(-\tau_{\nu,\eps})- \mathbf{U}^1_{\mathrm{wt},\eps}(-\tau_{\nu,\eps}-L_{\eps})\right|\leq C\re^{-(q-4\eta)/\eps}.
 \end{align}
 We define the interval $I_2 = [-\tau_{\nu,\eps}-2L_\eps, -\tau_{\nu,\eps}-L_\eps]$ and similarly split into subintervals $I_{2,j}$ and obtain corresponding estimates for the distances $g_{2,j}$ for $j=1,2,3,4,5$. Along the interval $I_{2,1}$ we again apply the Fenichel fibering principle and obtain that 
  \begin{align}
  g_{2,1}:=\left|\U_{\mathrm{fr},\eps}(-\tau_{\nu,\eps}-L_{\eps}-L_{1,\eps})- \mathbf{U}^1_{\mathrm{wt},\eps}(-\tau_{\nu,\eps}-L_{1,\eps})\right| \leq C\re^{-(2q-4\eta)/\eps}.
 \end{align}
 Similarly tracking through the other four subintervals, we obtain 
   \begin{align}
 g_{2,5}:= \left|\U_{\mathrm{fr},\eps}(-\tau_{\nu,\eps}-2L_{\eps})- \mathbf{U}^1_{\mathrm{wt},\eps}(-\tau_{\nu,\eps}-L_{\eps})\right| \leq C\re^{-2(q-4\eta)/\eps}
 \end{align}
 after another period, after which we define a new base point $p_2$ and repeat. Repeatedly applying the above argument, we obtain a sequence of translates $\mathbf{U}^n_{\mathrm{wt},\eps}$ satisfying $\mathbf{U}^n_{\mathrm{wt},\eps}(-\tau_{\nu,\eps})=p_n$, where $p_n$ denote the base points of the Fenichel fibers within $\mathcal{W}^\mathrm{u}(\Gamma_{\mathrm{wt},\eps})$ which contain $\U_{\mathrm{fr},\eps}(-\tau_{\nu,\eps}-nL_\eps)$ after successive periods. We note that 
   \begin{align}
 \left|\U_{\mathrm{fr},\eps}(-\tau_{\nu,\eps}-nL_{\eps})- \mathbf{U}^n_{\mathrm{wt},\eps}(-\tau_{\nu,\eps})\right|, \left|\mathbf{U}^{n-1}_{\mathrm{wt},\eps}(-\tau_{\nu,\eps})- \mathbf{U}^n_{\mathrm{wt},\eps}(-\tau_{\nu,\eps}-L_{\eps})\right| \leq C\re^{-n(q-4\eta)/\eps}.
 \end{align}
 Hence, the sequence $p_n$ is Cauchy and converges to a limit $p_\infty\in \Gamma_{\mathrm{wt},\eps}$. We define $T_\eps$ by the condition $\U_{\mathrm{wt},\eps}(-\tau_{\nu,\eps}+T_\eps)=p_\infty\in \Gamma_{\mathrm{wt},\eps}$. By construction, after each period (in reverse time), $\U_{\mathrm{fr},\eps}(-\tau_{\nu,\eps}-nL_\eps)$ asymptotically approaches $p_\infty$. Furthermore, by construction $\U_{\mathrm{fr},\eps}(-\tau_{\nu,\eps})$ is $\mathcal{O}(\eps)$-close to $\mathbf{U}^0_{\mathrm{wt},\eps}(-\tau_{\nu,\eps})$.
 Therefore $\U_{\mathrm{fr},\eps}(-\tau_{\nu,\eps})$ is $\mathcal{O}(\eps)$-close to  $\U_{\mathrm{wt},\eps}(-\tau_{\nu,\eps}+T_\eps)$ and contracts exponentially close to $\U_{\mathrm{wt},\eps}(\xi+T_\eps)$ in reverse time along the interval $\xi\in I_{1,1}$, after which $\U_{\mathrm{fr},\eps}(\xi)$ and $\U_{\mathrm{wt},\eps}(\xi+T_\eps)$ are uniformly exponentially close for all $\xi<-\tau_{\nu,\eps}-L_{1,\eps}$. Hence we obtain the desired estimate~\eqref{eq:est_R-}.

 Finally, to show that $T_\eps$ satisfies estimate~\eqref{e:takeoffest0}, we note that, without loss of generality, the specific translate $\U_{\mathrm{wt},\eps}(\xi)$ of the wave train can be chosen so that $\xi=0$ corresponds to its intersection with a transverse section across the fast front $\U_\f$ so that Proposition~\ref{prop:pointwise wave train} holds. In order to estimate $T_\eps$, we track the time required for the wave train to reach the jump point in the layer $w=0$ at which the fast front $\U_{\mathrm{fr},0}$ departs the critical manifold $\mathcal{M}_0$. We first consider the case $\U_*=1$. The wave train must traverse the entire left branch of the slow manifold $\mathcal{M}^\lr_\eps$ from $u = u_1$ to $u=\bar{u}_2$, then the fast front $\U_\bb$, then the right branch $\mathcal{M}^\rr_\eps$ from $u = \bar{u}_1$ to $u=1$. Proceeding as in~\cite[\S4.4]{CarterScheel} to bound the time spent near the folds and across the fast jumps, we obtain the  estimate~\eqref{e:takeoffest0} with
\begin{align}\label{ell0expression}
 \ell_0=\int_{u_1}^{\bar{u}_2} \frac{-c_{\mathrm{fr},0}f'(u)}{u - \gamma f(u) - a} \de u +\int_{\bar{u}_1}^{1} \frac{-c_{\mathrm{fr},0}f'(u)}{u - \gamma f(u) - a} \de u,
 \end{align}
 where we note by~\eqref{periodexpr} that $\ell_0 \in (\ell_{\lr},\ell_{\lr}+\ell_{\rr})$. In the case $\U_*=0$, the wave train reaches the layer $w=0$ at which the fast front $\U_{\mathrm{fr},0}$ departs the critical manifold after traversing the slow manifold $\mathcal{M}^\lr_\eps$ from $u = u_1$ to $u=0$. Hence the same estimate holds for $T_\eps$ upon replacing~\eqref{ell0expression} by
 \begin{align*}
 \ell_0=\int_{u_1}^{0} \frac{-c_{\mathrm{fr},0}f'(u)}{u - \gamma f(u) - a} \de u,
 \end{align*}
 where we now have $\ell_0 \in (0,\ell_{\lr})$.
\end{proof}

\section{Spectral analysis} \label{sec:spectral}

In this section, we analyze the point spectra of the appropriately weighted linearizations of~\eqref{FHN} about the pulled and pushed pattern-forming fronts and prove our spectral stability results, Theorems~\ref{t: pulled complete} and~\ref{t: pushed complete}. To simplify notation, we write $\u(x,t) = \ufr(x-c_{\mathrm{fr},\eps}t)$ for either front  whenever no distinction between pulled and pushed invasion is necessary. Thus, we take $\ufr = \upl$ and $c_{\mathrm{fr},\eps} = \clin$ in the case of pulled invasion, and $\ufr = \Ups$ and $c_{\mathrm{fr},\eps} = \cps$ in the case of pushed invasion. As in~\S\ref{sec:exist_PFF}, we denote by $\U_{\mathrm{fr},\eps} = (u_{\mathrm{fr},\eps},v_{\mathrm{fr},\eps},w_{\mathrm{fr},\eps})^\top$ the corresponding heteroclinic solution of the traveling-wave system~\eqref{eq:fast}. Throughout, we assume $a \in I_{\mathrm{fr}}$ and $\gamma \in (0,4)$, where $I_\mathrm{fr} = \big((3-\sqrt{5})/6,\frac{1}{2}\big)$ in the case of pulled invasion and $I_\mathrm{fr} = (0,1/3)$ in the case of pushed invasion.

\begin{figure}
\centering
\includegraphics[width=0.25\linewidth]{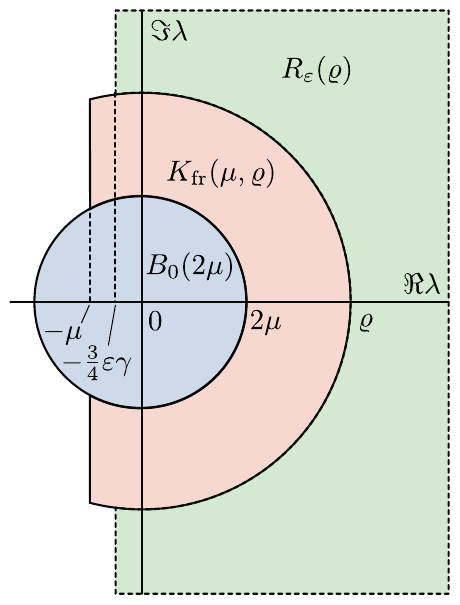}
\hspace{0.1\linewidth}
\includegraphics[width=0.25\linewidth]{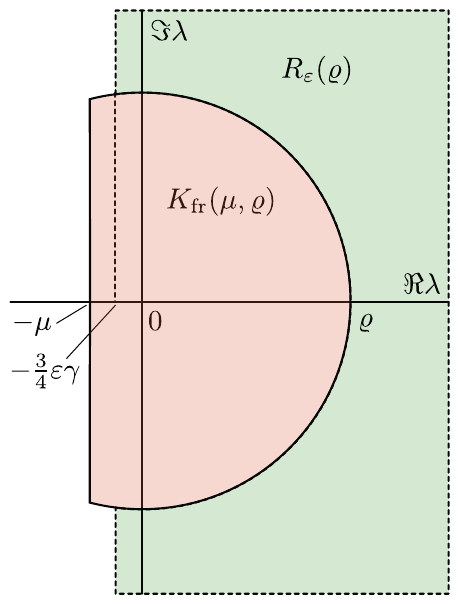}
\caption{Shown is the set $K_{\mathrm{fr}}(\mu,\varrho)$ in the case of pulled invasion (left) and pushed invasion (right) as well as the set $R_\eps(\rho)$ from Proposition~\ref{prop:reduction}. }
\label{fig:spectral_regions}
\end{figure}

Following the strategy outlined in~\S\ref{sec:strategy}, we first preclude unstable spectrum of sufficiently large modulus, thereby reducing the spectral analysis to the compact set
\begin{align}
K(\mu,\varrho) = \left\{\lambda \in \C : \Re(\lambda) \geq -\mu, |\lambda| \leq \varrho\right\}, \label{e:defK}
\end{align}
where $\mu,\varrho>0$ are independent of $\eps$. Next, we establish exponential dichotomies for the eigenvalue problems along the asymptotic wave train and the reduced front interface. Using roughness and pasting arguments, we then transfer these exponential dichotomies to the full eigenvalue problem along the pattern-forming front on $(-\infty,0]$ and $[0,\infty)$. For the construction of the exponential dichotomy on $[0,\infty)$, we need to restrict the spectral parameter $\lambda$ to the compact set
\begin{align}
K_{\mathrm{fr}}(\mu,\varrho) = \begin{cases}
K(\mu,\varrho) \setminus B_0(2\mu), & \text{in the case of pulled invasion},\\
K(\mu,\varrho), & \text{in the case of pushed invasion},
\end{cases} \label{e:defKfr}
\end{align}
where $B_0(2\mu)$ denotes the open ball centered at the origin with radius $2\mu$; see Figure~\ref{fig:spectral_regions}. We then employ Evans-function arguments to determine the point spectrum in $K_{\mathrm{fr}}(\mu,\varrho)$. Finally, to preclude unstable point spectrum in the ball $B_0(2\mu)$ in the case of pulled invasion, we separately analyze the eigenvalue problem near the origin using far-field/core decomposition.

\subsection{Reduction to a compact set}

Adapting rescaling arguments from~\cite{FHNSpectralWT,FHNpulled}, we preclude unstable spectrum of $\El_{\eta_-,\eta_+}[\ufr,c_{\mathrm{fr},\eps}]$ of sufficiently large modulus. Consequently, our spectral stability analysis reduces to the $\eps$-independent compact set $K(\mu,\varrho)$. 

\begin{prop}[Precluding large unstable spectrum] \label{prop:reduction}
Let $a \in I_{\mathrm{fr}}$,
$\gamma \in (0,4)$, and $\eta_{\max}>0$.
There exist constants $\eps_0,\varrho>0$ such that, for all
$0<\eps<\eps_0$ and $0\leq\eta_-\leq\eta_+\leq\eta_{\max}$,
the operator $\El_{\eta_-,\eta_+}[\ufr,c_{\mathrm{fr},\eps}]$ has no spectrum in the region
\begin{align} \label{e:defReps}
R_{\eps}(\varrho)
&= \left\{\lambda\in\C:
\Re(\lambda)\geq-\tfrac34\eps\gamma,
|\lambda|\geq\varrho\right\}.
\end{align}
\end{prop}
\begin{proof}
By~\eqref{e:approx_pulled} and~\eqref{e:approx_pushed}, there exist
$\eps$-independent constants $c_-,c_+>0$ such that
$c_-\leq c_{\mathrm{fr},\eps}\leq c_+$ for sufficiently small $\eps>0$. Throughout the proof, we write $C>0$ for constants independent of $\eps$ and $\eta_\pm$. Moreover, we abbreviate $\omega=\omega_{\eta_-,\eta_+}$ and introduce
\begin{align*}
a_1=\omega(\omega^{-1})',
\qquad
a_2=\omega(\omega^{-1})''.
\end{align*}
Since $\omega$ is nondecreasing, we have $a_1\leq0$. Moreover, by construction of $\omega$, we obtain
\begin{align}\label{e:omega_bound}
\|a_1\|_{L^\infty}+\|a_2\|_{L^\infty}\leq C
\end{align}
for $\eta_\pm \in [0,\eta_{\max}]$. 

The principal part of $\El_{\eta_-,\eta_+}[\ufr,c_{\mathrm{fr},\eps}]$ is given by
\begin{align*}
L_0=
\begin{pmatrix}
\partial_{\xi\xi}+(2a_1+c_{\mathrm{fr},\eps})\partial_\xi & 0\\
0 & c_{\mathrm{fr},\eps}\partial_\xi
\end{pmatrix},
\end{align*}
acting on $Y=L^2(\R)\times L^2(\R)$ with domain
$H^2(\R)\times H^1(\R)$.
By~\eqref{e:omega_bound} and Sobolev interpolation,
the first-order term $(2a_1+c_{\mathrm{fr},\eps})\partial_\xi$ is
$\partial_{\xi\xi}$-bounded with arbitrarily small relative
bound, uniformly in $\eta_\pm$.
Thus, standard resolvent estimates together with perturbation arguments as in~\cite[Appendix~A]{FHNSpectralWT} and the fact that $c_- \leq c_{\mathrm{fr},\eps} \leq c_+$,
yield a constant $\varrho_1>0$, independent of $\eps$
and $\eta_\pm$, such that
\begin{align*}
\{\lambda\in\C:\Re(\lambda)>\varrho_1\}
\subset \rho(\El_{\eta_-,\eta_+}[\ufr,c_{\mathrm{fr},\eps}]).
\end{align*}
Here we use that $\El_{\eta_-,\eta_+}[\ufr,c_{\mathrm{fr},\eps}]-L_0$
is $\eps$- and $\eta_\pm$-uniformly bounded on $Y$ by~\eqref{e:omega_bound}
and Propositions~\ref{prop:pointwise wave train}
and~\ref{prop:pointwise_estimates}.

It remains to exclude spectrum for
\begin{align*}
\lambda=b+\ri\kappa\Omega,\qquad
b\in[-\tfrac34\eps\gamma,\varrho_1],\qquad
\kappa\in\{\pm1\},\qquad \Omega\geq1.
\end{align*}
Following~\cite[Appendix~A]{FHNpulled}, we introduce
\begin{align*}
X=\sqrt{\Omega}\,\xi,\qquad
\mu=\Omega^{-1/2},\qquad W=\eps^{-1}w,
\end{align*}
and multiply the two components of the eigenvalue problem
by $\Omega^{-1}$ and $\eps^{-1}\Omega^{-1/2}$, respectively.
This yields the equivalent problem
\begin{align*}
(\El_{1,\mu}+\El_{2,\mu})
\begin{pmatrix}u\\W\end{pmatrix}=0,
\end{align*}
where
\begin{align*}
\El_{1,\mu}=
\begin{pmatrix}
\partial_{XX}-\ri\kappa & 0\\
0 & c_{\mathrm{fr},\eps}\partial_X-\mu q_\mu(X)-\dfrac{\ri\kappa}{\mu}
\end{pmatrix}, \qquad
\El_{2,\mu}=
\begin{pmatrix}
\mu(2a_1(\mu X)+c_{\mathrm{fr},\eps})\partial_X+\mu^2V_\mu(X)
&-\eps\mu^2\\
\mu&0
\end{pmatrix},
\end{align*}
with
\begin{align*}
q_\mu(X)&=b+\eps\gamma-c_{\mathrm{fr},\eps}a_1(\mu X),\qquad
V_\mu(X) =f'(u_{\mathrm{fr},\eps}(\mu X))
+a_2(\mu X)+c_{\mathrm{fr},\eps}a_1(\mu X)-b.
\end{align*}
Since $c_- \leq c_{\mathrm{fr},\eps} \leq c_+$, $a_1\leq0$, and
$b\geq-\frac34\eps\gamma$, we have $
q_\mu(X)\geq\tfrac14\eps\gamma$ for $X \in \R$. Consequently, the second diagonal entry of
$\El_{1,\mu}$ is invertible on $L^2(\R)$, with
\begin{align*}
\left\|
\left(c_{\mathrm{fr},\eps}\partial_X-\mu q_\mu
-\frac{\ri\kappa}{\mu}\right)^{-1}
\right\|_{L^2\to L^2}
\leq\frac{4}{\mu\eps\gamma}.
\end{align*}
Combining the latter with the standard resolvent bound $\|(\partial_{X}^2-\ri\kappa)^{-1}\|_{L^2\to H^2}\leq C$, the estimate~\eqref{e:omega_bound},
and the $\eps$-uniform bound on $f'(u_{\mathrm{fr},\eps})$ obtained from Propositions~\ref{prop:pointwise wave train} and~\ref{prop:pointwise_estimates}, we arrive at
\begin{align*}
\|\El_{2,\mu}\El_{1,\mu}^{-1}\|_{Y\to Y}
\leq C\mu,
\qquad 0<\mu\leq1.
\end{align*}
Thus, for $\mu>0$ sufficiently small, independently
of $\eps$ and $\eta_\pm$, the operator
$I+\El_{2,\mu}\El_{1,\mu}^{-1}$ is invertible by a Neumann series. It follows that $
\El_{1,\mu}+\El_{2,\mu}
=(I+\El_{2,\mu}\El_{1,\mu}^{-1})\El_{1,\mu}$ is invertible as well. Undoing the rescaling, we conclude that there exists $\varrho_2>0$, independent of $\eps$ and $\eta_\pm$,
such that $\El_{\eta_-,\eta_+}[\ufr,c_{\mathrm{fr},\eps}]-\lambda$ is invertible whenever $-\tfrac34\eps\gamma\leq\Re(\lambda)\leq\varrho_1$ and $|\Im(\lambda)|>\varrho_2$, which concludes the proof.
\end{proof}

\subsection{Eigenvalue problem along the asymptotic wave train}

We establish exponential dichotomies for the first-order formulation of the eigenvalue problem along the asymptotic wave train
$\U_{\mathrm{wt},\eps} = (u_{\mathrm{wt},\eps},v_{\mathrm{wt},\eps},w_{\mathrm{wt},\eps})^\top$, which reads
\begin{align} \label{e:ev_wt}
\Psi_\xi &= A(u_{\mathrm{wt},\eps}(\xi),c_{\mathrm{fr},\eps},\eps,\lambda) \Psi.
\end{align}
In~\cite{FHNSpectralWT}, we proved that the spectrum of
$\El[\uwt,c_{\mathrm{fr},\eps}]$ lies strictly in the open left-half plane, except a touching at the origin.
By Palmer's theorem, cf.~\cite[Theorem~3.2]{SandstedeReview},
system~\eqref{e:ev_wt} admits an exponential dichotomy on $\R$
for every $\lambda \in \C \setminus \Sigma(\El[\uwt,c_{\mathrm{fr},\eps}])$.
Moreover, roughness of exponential dichotomies
\cite[Proposition~5.1]{COP} implies that the rank of the associated
dichotomy projection is locally constant in $\lambda$, and hence
constant on each connected component of
$\C \setminus \Sigma(\El[\uwt,c_{\mathrm{fr},\eps}])$.
Combining these observations with Lemma~\ref{lem:lambda_large}
and~\cite[Theorem~1.2]{FHNSpectralWT} yields the following result.

\begin{prop}[Exponential dichotomy along the wave train] \label{prop:spec_wt}
Let $a \in I_{\mathrm{fr}}$ and $\gamma \in (0,4)$. Provided $\eps > 0$ is sufficiently small, we have $\Sigma(\El[\uwt,c_{\mathrm{fr},\eps}]) \subset \{\lambda \in \C : \Re(\lambda) < 0\} \cup \{0\}$. Moreover, system~\eqref{e:ev_wt} has for each $\lambda \in \C$ to the right of $\Sigma(\El[\uwt,c_{\mathrm{fr},\eps}])$ an exponential dichotomy on $\R$ with projections $P_{\mathrm{wt},\eps}(\xi;\lambda)$ of rank $1$.
\end{prop}

Since $0$ belongs to the spectrum of $\El[\uwt,c_{\mathrm{fr},\eps}]$, the exponential
dichotomy constants in Proposition~\ref{prop:spec_wt} cannot be chosen
uniformly in $\lambda$ as $\lambda$ approaches the origin.
We show that, by introducing a small exponential weight $\eta$ and restricting to the compact set $K(\mu,\varrho)$, given by~\eqref{e:defK}, the weighted eigenvalue problem
\begin{align} \label{e:ev_wt_weighted}
\Psi_\xi &= \left(A(u_{\mathrm{wt},\eps}(\xi),c_{\mathrm{fr},\eps},\eps,\lambda) + \eta \right) \Psi
\end{align}
admits an exponential dichotomy on $\R$ with the same rank-$1$
projections $P_{\mathrm{wt},\eps}(\xi;\lambda)$, but with
constants that are uniform in both $\lambda$ and $\eps$. The proof follows the approach of~\cite[Proposition~5.1]{FHNSpectralWT} and exploits the fast-slow geometry of the wave train. Along the fast jumps, we reduce the limiting eigenvalue problems to self-adjoint Sturm--Liouville problems and use the monotonicity of the profiles to establish exponential dichotomies. Along the slow manifold, the required dichotomies follow from uniform hyperbolicity. Finally, we combine these local dichotomies using roughness and pasting arguments and extend them periodically to obtain the desired exponential dichotomy on $\R$.

\begin{prop}[Uniform exponential dichotomy along the wave train] \label{prop:exp_di_wt_weighted}
Let $a \in I_{\mathrm{fr}}$, $\gamma \in (0,4)$, and $\varrho > 0$. For each $\eta,\nu > 0$ sufficiently small, there exist constants $C,\mu > 0$ such that, provided $0 < \eps \ll 1$, system~\eqref{e:ev_wt_weighted} possesses for each $\lambda \in K(\mu,\varrho)$ an exponential dichotomy on $\R$ with $\lambda$- and $\eps$-independent constants and rank-$1$ projections $P_{\mathrm{wt},\eps}(\xi;\lambda)$, satisfying
\begin{align} \label{e:takeoffest}
\left\|P_{\mathrm{wt},\eps}(T_\eps - \tau_{\nu,\eps};\lambda) - \mathcal{P}(u_*,c_{\mathrm{fr},0},0,\lambda)\right\| \leq \frac12,
\end{align}
where $\tau_{\nu,\eps} = -\frac1\nu \log(\eps)$ and $\mathcal P(u,c,\eps,\lambda)$ denotes the spectral
projection onto the stable subspace of the matrix
$A(u,c,\eps,\lambda) + \eta$.
\end{prop}
\begin{proof}
We first establish an exponential dichotomy on $\R$ for the weighted
reduced eigenvalue problem
\begin{align} \label{e:reducedfast}
\Psi_\xi
&= \left(A(u_i(\xi),c_{\mathrm{fr},0},0,\lambda)+\eta\right)\Psi,
\qquad i=\f,\bb,
\end{align}
along the front and back. By Proposition~\ref{prop:frontback}, there exist $\lambda$-independent
constants $C,\upsilon>0$ such that
\begin{align} \label{asympmatrixestR2}
\begin{split}
\left\|A(u_\f(-\xi),c_{\mathrm{fr},0},0,\lambda)-A(u_2,c_{\mathrm{fr},0},0,\lambda)\right\|,
\left\|A(u_\bb(-\xi),c_{\mathrm{fr},0},0,\lambda)-A(\bar u_2,c_{\mathrm{fr},0},0,\lambda)\right\|
&\leq C\re^{-\upsilon\xi},\\
\left\|A(u_\f(\xi),c_{\mathrm{fr},0},0,\lambda)-A(u_1,c_{\mathrm{fr},0},0,\lambda)\right\|,
\left\|A(u_\bb(\xi),c_{\mathrm{fr},0},0,\lambda)-A(\bar u_1,c_{\mathrm{fr},0},0,\lambda)\right\|
&\leq \frac{C}{1+\xi},
\end{split}
\end{align}
for $\xi\geq0$ and $\lambda \in \C$.
Take $0<\eta<c_{\mathrm{fr},0}/2$ and $0 < \mu < c_{\mathrm{fr},0}\eta - \eta^2$. Since $f'(u_2),f'(\bar u_2)<0$, and $f'(u_1)=f'(\bar u_1)=0$, the asymptotic matrices
$A(u_j,c_{\mathrm{fr},0},0,\lambda)+\eta$ and $A(\bar u_j,c_{\mathrm{fr},0},0,\lambda)+\eta$
are hyperbolic for $\lambda\in K(\mu,\varrho)$, $j = 1,2$, with $\lambda$-uniform spectral gap and precisely one eigenvalue of negative real part.
Hence, by~\cite[Lemma~3.4]{PAL}, system~\eqref{e:reducedfast}
admits for all $\lambda\in K(\mu,\varrho)$ exponential dichotomies on both $(-\infty,0]$
and $[0,\infty)$ for $i=\f,\bb$ with rank-one projections.
Fix $i\in\{\f,\bb\}$ and $\lambda\in K(\mu,\varrho)$, and let $\Psi$
be a bounded solution to~\eqref{e:reducedfast}.
Its last component satisfies $w'=(\eta+\lambda/c_{\mathrm{fr},0})w$ and therefore
vanishes.
Thus, $\Psi=(u_\circ,v_\circ,0)^\top$, where
$v_\circ=u_\circ'-\eta u_\circ$ and $u_\circ$ solves the Sturm--Liouville problem
\begin{align*}
(\partial_\xi-\eta)^2u
+c_{\mathrm{fr},0}(\partial_\xi-\eta)u+f'(u_i)u=\lambda u.
\end{align*}
The associated spatial eigenvalues at $+\infty$ are
\begin{align*}
\nu_\pm(\lambda)
=\eta-\frac{c_{\mathrm{fr},0}\pm\sqrt{c_{\mathrm{fr},0}^2+4\lambda}}{2}.
\end{align*}
Since $\Re\nu_+(\lambda)\leq\eta-c_{\mathrm{fr},0}/2$ and $0<\eta<c_{\mathrm{fr},0}/2$,
the decay associated with this stable eigenvalue and localization
at $-\infty$ imply that
$\widetilde u_\circ(\xi)=\re^{(c_{\mathrm{fr},0}/2-\eta)\xi}u_\circ(\xi)$
belongs to $H^2(\R)$ and solves the self-adjoint Sturm--Liouville
problem
\begin{align} \label{e:SL_problem2}
\widetilde u''
+\left(f'(u_i)-\frac{c_{\mathrm{fr},0}^2}{4}\right)\widetilde u
=\lambda\widetilde u,
\end{align}
whose essential spectrum lies to the left of $K(\mu,\varrho)$ by the fact that $f'(u_2),f'(\bar u_2)<0$, $f'(u_1)=f'(\bar u_1)=0$,
$0 < \eta < c_{\mathrm{fr},0}/2$, and $0 < \mu < \smash{c_{\mathrm{fr},0}\eta - \eta^2}$. At $\lambda=0$, equation~\eqref{e:SL_problem2} admits the solution
$\widetilde u_0(\xi)=\smash{\re^{c_{\mathrm{fr},0}\xi/2}u_i'(\xi)}$, which has no zeros by
Proposition~\ref{prop:frontback}. Applying~\cite[Theorem~5.5]{Sattinger}, we infer that the Sturm--Liouville problem~\eqref{e:SL_problem2} has no positive eigenvalues, while self-adjointness excludes nonreal eigenvalues. Moreover, $\widetilde u_0$ spans the one-dimensional space of solutions
at $\lambda=0$ that decay at $-\infty$, but
$\widetilde u_0 \notin L^2(\R)$ by Proposition~\ref{prop:frontback}.
Thus, $0$ is not an eigenvalue  of~\eqref{e:SL_problem2} either. Let $-\lambda_0 < 0$ be the largest eigenvalue of~\eqref{e:SL_problem2} and take $0 < \mu < \min\{c_{\mathrm{fr},0}\eta-\eta^2,\lambda_0\}$. It then follows that $\widetilde u_\circ=0$, $u_\circ=v_\circ=0$, and $\Psi=0$. By~\cite[Proposition~2.1]{PAL}, system~\eqref{e:reducedfast}
therefore admits an exponential dichotomy on $\R$ with rank-one
projections $P_i(\xi;\lambda)$ for each $\lambda\in K(\mu,\varrho)$.
Compactness of $K(\mu,\varrho)$, continuous dependence on $\lambda$,
and roughness of exponential dichotomies,
cf.~\cite[Proposition~5.1]{COP}, allow the dichotomy constants
to be chosen independently of $\lambda$.
Finally,~\cite[Lemma~3.4]{PAL} and its proof, together
with~\eqref{asympmatrixestR2}, yield $\lambda$-independent
constants $K,\alpha_0>0$ such that
\begin{align} \label{projest1R2}
\begin{split}
\left\|P_\f(-\xi;\lambda)-\mathcal P(u_2,c_{\mathrm{fr},0},0,\lambda)\right\|,
\left\|P_\bb(-\xi;\lambda)-\mathcal P(\bar u_2,c_{\mathrm{fr},0},0,\lambda)\right\|
&\leq K\re^{-\alpha_0\xi},\\
\left\|P_\f(\xi;\lambda)-\mathcal P(u_1,c_{\mathrm{fr},0},0,\lambda)\right\|,
\left\|P_\bb(\xi;\lambda)-\mathcal P(\bar u_1,c_{\mathrm{fr},0},0,\lambda)\right\|
&\leq \frac{K}{1+\xi},
\end{split}
\end{align}
for $\xi\geq0$ and $\lambda\in K(\mu,\varrho)$.

We transfer these dichotomies to system~\eqref{e:ev_wt_weighted}
on the intervals $\mathcal I_\f=[-\frac1\chi,\frac1\chi]$ and
$\mathcal I_\bb
=[L_{\lr,\eps}-\frac1\chi,L_{\lr,\eps}+\frac1\chi]$.
For $0<\eps\ll\chi\ll1$,
Proposition~\ref{prop:pointwise wave train}, estimates~\eqref{e:approx_pulled} and~\eqref{e:approx_pushed}, and roughness,
cf.~\cite[Proposition~5.1]{COP}, yield exponential
dichotomies on $\mathcal I_i$, $i=\f,\bb$, with $\lambda$-,
$\eps$-, and $\chi$-independent constants and rank-one projections
$Q_{i,\eps}(\xi;\lambda)$ satisfying
\begin{align} \label{projest2R2}
\begin{split}
\left\|Q_{\f,\eps}(\xi;\lambda)-P_\f(\xi;\lambda)\right\|
&\leq C\delta_0(\chi),
\qquad \xi\in\mathcal I_\f,\\
\left\|Q_{\bb,\eps}(\xi;\lambda)
-P_\bb(\xi-L_{\lr,\eps};\lambda)\right\|
&\leq C\delta_0(\chi),
\qquad \xi\in\mathcal I_\bb,
\end{split}
\end{align}
for $\lambda\in K(\mu,\varrho)$, where $C>0$ is independent
of $\lambda$, $\chi$, and $\eps$.

We proceed with establishing exponential dichotomies for~\eqref{e:ev_wt_weighted} on the intervals
$\smash{\mathcal J_{\lr,\chi}
=[\frac1\chi,L_{\lr,\eps}-\frac1\chi]}$ and
$\smash{\mathcal J_{\rr,\chi}
=[L_{\lr,\eps}+\frac1\chi,L_\eps-\frac1\chi]}$. For $0<\eps\ll\widetilde\chi\ll1$,
Proposition~\ref{prop:pointwise wave train}, estimates~\eqref{e:approx_pulled} and~\eqref{e:approx_pushed}, and the fact that $0 < \eta < c_{\mathrm{fr},0}/2$ and $0 < \mu < c_{\mathrm{fr},0}\eta - \eta^2$ imply that the
coefficient matrix
$B_{\mathrm{wt}}(\xi;\eps,\lambda)
:=A(u_{\mathrm{wt},\eps}(\xi),c_{\mathrm{fr},\eps},\eps,\lambda)+\eta$ is uniformly bounded and hyperbolic for
$\xi \in \mathcal J_{\lr,\widetilde\chi}\cup\mathcal J_{\rr,\widetilde\chi}$
and $\lambda\in K(\mu,\varrho)$.
The bound and spectral gap are independent of $\xi$, $\lambda$,
$\eps$, and $\widetilde\chi$.
Moreover, the same proposition gives
$\|\partial_\xi B_{\mathrm{wt}}(\xi;\eps,\lambda)\|
\leq C_0\delta_0(\widetilde\chi)$ there, with $C_0>0$ independent
of these parameters.
Noting that
$\{\xi+y:\xi\in\mathcal J_{i,\chi},\ y\in[-1,1]\}
\subset\mathcal J_{i,2\chi}$
for $i=\lr,\rr$ and $0<\eps\ll\chi\ll1$, we
apply~\cite[Proposition~A.3]{BDR2} on the enlarged intervals.
For $0<\eps\ll\chi\ll1$, we obtain for all $\lambda \in K(\mu,\varrho)$ exponential
dichotomies for~\eqref{e:ev_wt_weighted} on $\mathcal J_{i,\chi}$ with $\lambda$-, $\eps$-,
and $\chi$-independent constants and rank-one projections
$Q_{i,\eps}(\xi;\lambda)$ satisfying
\begin{align} \label{projest3R2}
\left\|Q_{i,\eps}(\xi;\lambda)
-\mathcal P(u_{\mathrm{wt},\eps}(\xi),c_{\mathrm{fr},\eps},\eps,\lambda)\right\|
\leq C_1\delta_0(2\chi),
\qquad \xi\in\mathcal J_{i,\chi},
\end{align}
where $C_1>0$ is independent of $\xi$, $\eps$, $\lambda$,
and $\chi$.

Periodicity transfers each local dichotomy to the
$L_\eps$-translates of its interval.
We paste the dichotomies on $\mathcal I_\f$, $\mathcal J_\lr := \mathcal{J}_{\lr,\chi}$,
$\mathcal I_\bb$, and $\mathcal J_\rr := \mathcal{J}_{\rr,\chi}$, and their translates,
using~\cite[Lemma~B.2]{BengeldeRijk2025}, to obtain an exponential dichotomy of~\eqref{e:ev_wt_weighted}
on an interval of length $2L_\eps$.
An application of~\cite[Theorem~1]{Palmer1987} then yields the
desired dichotomy on $\R$.
To this end, combining~\eqref{projest1R2}-\eqref{projest3R2} and estimates~\eqref{e:approx_pulled} and~\eqref{e:approx_pushed},
with Proposition~\ref{prop:pointwise wave train}, we find, for
$0<\eps\ll\chi\ll1$, that
\begin{align} \label{projest4R2}
\begin{split}
&\left\|Q_{\f,\eps}\left(-\tfrac1\chi;\lambda\right)
-Q_{\rr,\eps}\left(L_\eps-\tfrac1\chi;\lambda\right)\right\|,
\left\|Q_{\f,\eps}\left(\tfrac1\chi;\lambda\right)
-Q_{\lr,\eps}\left(\tfrac1\chi;\lambda\right)\right\|,\\
&\left\|Q_{\bb,\eps}
\left(L_{\lr,\eps}-\tfrac1\chi;\lambda\right)
-Q_{\lr,\eps}
\left(L_{\lr,\eps}-\tfrac1\chi;\lambda\right)\right\|,
\left\|Q_{\bb,\eps}
\left(L_{\lr,\eps}+\tfrac1\chi;\lambda\right)
-Q_{\rr,\eps}
\left(L_{\lr,\eps}+\tfrac1\chi;\lambda\right)\right\|
<\frac12
\end{split}
\end{align}
for $\lambda\in K(\mu,\varrho)$.
By~\cite[Lemma~A.1]{BengeldeRijk2025}, the subspaces
$Q_{\lr,\eps}(\frac1\chi;\lambda)[\C^3]$
and $\ker Q_{\f,\eps}(\frac1\chi;\lambda)$ are complementary and the projection onto the former along the latter is uniformly
bounded in $\eps$, $\chi$, and $\lambda$. Moreover, the period estimates in
Proposition~\ref{prop:pointwise wave train} ensure that all four
intervals have length at least $2/\chi$ when
$0<\eps\ll\chi\ll1$.
Applying~\cite[Lemma~B.2]{BengeldeRijk2025} at $\xi=1/\chi$,
we obtain for $\lambda \in K(\mu,\varrho)$ an exponential dichotomy for~\eqref{e:ev_wt_weighted} on
$\mathcal I_\f\cup\mathcal J_\lr$
with $\eps$-, $\chi$-, and $\lambda$-independent constants
and projections $\mathcal Q_{1,\eps}(\xi;\lambda)$ satisfying
\begin{align} \label{projest5R2}
\left\|\mathcal Q_{1,\eps}
\left(L_{\lr,\eps}-\tfrac1\chi;\lambda\right)
-Q_{\lr,\eps}
\left(L_{\lr,\eps}-\tfrac1\chi;\lambda\right)\right\|
\leq C_2\delta_0(\chi),
\end{align}
where $C_2>0$ is independent of $\eps$, $\lambda$, and $\chi$. Combining~\eqref{projest4R2} and~\eqref{projest5R2},
and decreasing $\chi$ if necessary, yields
\begin{align} \label{projest6R2}
\left\|\mathcal Q_{1,\eps}
\left(L_{\lr,\eps}-\tfrac1\chi;\lambda\right)
-Q_{\bb,\eps}
\left(L_{\lr,\eps}-\tfrac1\chi;\lambda\right)\right\|
<\frac12+C_2\delta_0(\chi)<\frac34
\end{align}
for $\lambda\in K(\mu,\varrho)$.
Thus, another application
of~\cite[Lemmas~A.1 and B.2]{BengeldeRijk2025}
yields an exponential dichotomy for~\eqref{e:ev_wt_weighted} on
$\mathcal I_\f\cup\mathcal J_\lr\cup\mathcal I_\bb$
with uniform constants.
Continuing in this manner, the endpoint estimates in~\cite[Lemma~B.2]{BengeldeRijk2025}
keep the correction at each subsequent junction small.
Since only seven pasting steps are needed,~\eqref{projest4R2}
yields an exponential dichotomy on $[-1/\chi,2L_\eps-1/\chi]$
with $\eps$-, $\chi$-, and $\lambda$-independent constants
and rank-one projections.
The coefficient matrix is uniformly bounded. Hence,~\cite[Theorem~1]{Palmer1987} implies that~\eqref{e:ev_wt_weighted} admits an exponential
dichotomy on $\R$ for all $\lambda \in K(\mu,\varrho)$ with $\lambda$- and $\eps$-independent
constants and rank-one projections.
Finally, weighting shifts all Floquet exponents by $\eta$
without changing their generalized eigenspaces.
For $\lambda\in K(\mu,\varrho)$ to the right of $\Sigma(\El[\uwt,c_{\mathrm{fr},\eps}])$, both the weighted
and unweighted dichotomies have stable rank one by the preceding
construction and Proposition~\ref{prop:spec_wt}, so their
projections agree.

Finally, we prove  estimate~\eqref{e:takeoffest}. First, Propositions~\ref{prop:frontinterface_pulled},~\ref{prop:frontinterface_pushed}, and~\ref{prop:pointwise_estimates} yield, provided $0 < \eps \ll \nu \ll 1$, that
\begin{align} \label{e:takeoffest2}
|u_{\mathrm{wt},\eps}(T_\eps - \tau_{\nu,\eps}) - u_*| \leq C_*\eps|\log(\eps)|
\end{align}
for some $\eps$-independent constant $C_* > 0$. On the other hand, the estimate~\eqref{e:takeoffest0} in Proposition~\ref{prop:pointwise_estimates} implies that, provided $0 < \eps \ll \chi \ll 1$, the translate $T_\eps$ lies in one of the intervals $\mathcal{J}_{\lr}$ or $\mathcal{J}_{\rr}$ at a distance of at least $\frac12 \eps^{-1} \ell_*$ from the boundary, where $\ell_* := \min\{|\ell_0|,|\ell_0 - \ell_\lr|,|\ell_0 - \ell_\lr - \ell_\rr|\} > 0$. Hence, since system~\eqref{e:ev_wt_weighted} admits for each $\lambda \in K(\mu,\varrho)$ exponential dichotomies on $\mathcal{J}_i$ with projections $Q_{i,\eps}(\xi;\lambda)$ and on $\R$ with projections $P_{\mathrm{wt},\eps}(\xi;\lambda)$, it follows from~\cite[Lemma~B.3]{BengeldeRijk2025} that, provided $0 < \eps \ll \nu \ll \chi \ll 1$, there exist $\eps$- and $\lambda$-independent constants $C_4,\upsilon_4 > 0$ such that
\begin{align*}
\left\|Q_{i,\eps}(T_\eps - \tau_{\nu,\eps};\lambda) - P_{\mathrm{wt},\eps}(T_\eps - \tau_{\nu,\eps};\lambda)\right\| \leq C_4\re^{-\upsilon_4/\eps}
\end{align*}
for all $\lambda \in K(\mu,\varrho)$, where $i = \lr$ or $i = \rr$. Combining the latter with the estimates~\eqref{e:approx_pulled},~
\eqref{e:approx_pushed},~\eqref{projest3R2}, and~\eqref{e:takeoffest2} yields~\eqref{e:takeoffest} for $0 < \eps \ll \nu \ll \chi \ll 1$, which completes the proof.
\end{proof}

\subsection{Eigenvalue problem along the reduced front interface}

By Proposition~\ref{prop:pointwise_estimates}, the front interface of $\U_{\mathrm{fr},\eps}$ is approximated by the heteroclinic solution $\U_{\mathrm{fr},0} = (u_{\mathrm{fr},0},v_{\mathrm{fr},0},0)^\top$ to the layer problem~\eqref{eq:layer}. In this subsection, we analyze the eigenvalue problem along this reduced front interface, which reads
\begin{align} \label{e:ev_fr_reduced}
\Psi_\xi &= A(u_{\mathrm{fr},0}(\xi),c_{\mathrm{fr},0},0,\lambda) \Psi.
\end{align}
To prove Theorems~\ref{t: pulled complete} and~\ref{t: pushed complete}, we aim to identify nontrivial solutions to the full eigenvalue problem $\El[\ufr,c_{\mathrm{fr},\eps}]\u=\lambda\u$ that decay exponentially at least at rate
\begin{align}
\eta_{\mathrm{fr},\eps}:=
\begin{cases}
\etalin, & \text{in the case of pulled invasion},\\
\eta_*, & \text{in the case of pushed invasion},
\end{cases}\label{e:defetafr}
\end{align}
as $\xi \to \infty$, and remain bounded or grow exponentially at rate at most $\eta>0$ as $\xi \to -\infty$. By the approximations~\eqref{e:approx_pulled} and~\eqref{e:approx_pushed} and identity~\eqref{e:defeta0}, we have
\begin{align*}
\eta_{\mathrm{fr},0}:=\lim_{\eps\to0}\eta_{\mathrm{fr},\eps}
=\frac{c_{\mathrm{fr},0}}{2}.
\end{align*}
This motivates the study of the weighted reduced eigenvalue problem
\begin{align} \label{e:ev_fr_reduced_left}
\Psi_\xi &= \left(A(u_{\mathrm{fr},0}(\xi),c_{\mathrm{fr},0},0,\lambda) + \eta\right)\Psi
\end{align}
on $(-\infty,0]$, and the weighted reduced eigenvalue problem
\begin{align} \label{e:ev_fr_reduced_right}
\Psi_\xi &= \left(A(u_{\mathrm{fr},0}(\xi),c_{\mathrm{fr},0},0,\lambda) + \eta_{\mathrm{fr},0}\right)\Psi
\end{align}
on $[0,\infty)$. We establish exponential dichotomies for~\eqref{e:ev_fr_reduced_left} on $(-\infty,0]$ for all $\lambda\in K(\mu,\varrho)$ and for~\eqref{e:ev_fr_reduced_right} on $[0,\infty)$ for all $\lambda\in K_{\mathrm{fr}}(\mu,\varrho)$. Using these dichotomies, we construct an Evans function whose zeros detect solutions to~\eqref{e:ev_fr_reduced} that decay exponentially at a rate greater than $\eta_{\mathrm{fr},0}$ as $\xi\to\infty$ and remain bounded or grow exponentially at rate at most $\eta$ as $\xi\to-\infty$.

\begin{prop}[Exponential dichotomies and Evans function along the reduced front interface] \label{prop:exp_di_front_interface}
Take\\ $a \in I_{\mathrm{fr}}$, $\gamma \in (0,4)$, and $\varrho > 0$. For each sufficiently small $\eta > 0$, there exists a constant $\mu > 0$ such that the following holds:
\begin{itemize}
\item[(i)] There exist constants $C,\upsilon > 0$ such that system~\eqref{e:ev_fr_reduced_left} admits for each $\lambda \in K(\mu,\varrho)$ an exponential dichotomy on $(-\infty,0]$ with $\lambda$-independent constants and rank-one projections $P_{\mathrm{fr},-,0}(\xi;\lambda)$, satisfying
\begin{align} \label{e:takeoff3}
\left\|P_{\mathrm{fr},-,0}(\xi;\lambda) -\mathcal{P}(u_*,c_{\mathrm{fr},0},0,\lambda)\right\| \leq C\re^{\upsilon \xi}
\end{align}
for $\xi \leq 0$ and $\lambda \in K(\mu,\varrho)$, where $\mathcal P(u,c,\eps,\lambda)$ denotes the spectral
projection onto the stable subspace of the matrix
$A(u,c,\eps,\lambda) + \eta$.
\item[(ii)] System~\eqref{e:ev_fr_reduced_right} admits for each $\lambda \in K_{\mathrm{fr}}(\mu,\varrho)$ an exponential dichotomy on $[0,\infty)$ with $\lambda$-independent constants and rank-one projections $P_{\mathrm{fr},+,0}(\xi;\lambda)$.
\item[(iii)] There exist continuous maps $\smash{B_{\mathrm{fr},0}^\mathrm{u}} \colon K(\mu,\varrho) \to \C^{3 \times 2}$ and $\smash{B_{\mathrm{fr},0}^\mathrm{s}} \colon K_{\mathrm{fr}}(\mu,\varrho) \to \C^{3 \times 1}$ such that $\smash{B_{\mathrm{fr},0}^\mathrm{u}}(\lambda)$ is a basis of $\ker(P_{\mathrm{fr},-,0}(0;\lambda))$ for $\lambda \in K(\mu,\varrho)$ and $\smash{B_{\mathrm{fr},0}^\mathrm{s}}(\lambda)$ is a basis of $P_{\mathrm{fr},+,0}(0;\lambda)[\C^3]$ for $\lambda \in K_{\mathrm{fr}}(\mu,\varrho)$. Moreover, $\smash{B_{\mathrm{fr},0}^{\mathrm{u}}}$ is analytic on the interior $K(\mu,\varrho)^\circ$ and $\smash{B_{\mathrm{fr},0}^{\mathrm{s}}}$ is analytic on $K_{\mathrm{fr}}(\mu,\varrho)^\circ$. The associated Evans function $\mathcal{E}_0 \colon K_{\mathrm{fr}}(\mu,\varrho) \to \C$, defined by
\begin{align*}
\mathcal{E}_0(\lambda) = \det\left(\smash{B_{\mathrm{fr},0}^\mathrm{u}}(\lambda)\mid \smash{B_{\mathrm{fr},0}^\mathrm{s}}(\lambda)\right),
\end{align*}
has no zeros in the case of pulled invasion, whereas in the case of pushed invasion its only zero is a simple root at $\lambda = 0$.
\end{itemize}
\end{prop}
\begin{proof}
By Propositions~\ref{prop:frontinterface_pulled} and~\ref{prop:frontinterface_pushed}, there exist $\lambda$-independent constants $C,\upsilon>0$ such that
\begin{align} \label{asympmatrixestR1}
\left\|A(u_{\mathrm{fr},0}(-\xi),c_{\mathrm{fr},0},0,\lambda)-A(u_*,c_{\mathrm{fr},0},0,\lambda)\right\|,
\left\|A(u_{\mathrm{fr},0}(\xi),c_{\mathrm{fr},0},0,\lambda)-A(a,c_{\mathrm{fr},0},0,\lambda)\right\|
\leq C\re^{-\upsilon\xi}
\end{align}
for $\xi\geq0$ and $\lambda \in \C$.
Fix $0<\eta<\eta_{\mathrm{fr},0}$. Take $0 < \mu < \mu_{\mathrm{fr}}$, where $\mu_{\mathrm{fr}} := c_{\mathrm{fr},0}\eta - \eta^2$ in case of pulled invasion and $\mu_{\mathrm{fr}} :=\min\{c_{\mathrm{fr},0}\eta - \eta^2,(1-3a)^2/8\}$ in case of pushed invasion. Since $f'(u_*)<0$, the asymptotic matrix
$A(u_*,c_{\mathrm{fr},0},0,\lambda)+\eta $ is hyperbolic with a $\lambda$-uniform spectral gap and precisely one eigenvalue of negative real part for all $\lambda \in K(\mu,\varrho)$. Moreover, using $f'(a)=a(1-a)$ and recalling that $2\eta_{\mathrm{fr},0} = c_{\mathrm{fr},0}$, we find that the asymptotic matrix
$A(a,c_{\mathrm{fr},0},0,\lambda)+\eta_{\mathrm{fr},0} $ is hyperbolic with a $\lambda$-uniform spectral gap and precisely one eigenvalue of negative real part for all $\lambda \in K_{\mathrm{fr}}(\mu,\varrho)$. Assertions~(i) and~(ii) now follow from~\cite[Lemma~3.4]{PAL} and its proof.

Since~\eqref{e:ev_fr_reduced_left} and~\eqref{e:ev_fr_reduced_right} depend continuously on $\lambda$ and the subspaces $\ker(P_{\mathrm{fr},-,0}(0;\lambda))$ and $P_{\mathrm{fr},+,0}(0;\lambda)[\C^3]$ are uniquely determined by~\cite[p.~19]{COP}, it follows by roughness of exponential dichotomies, cf.~\cite[Proposition~5.1]{COP}, that   there exist continuous maps $B_{\mathrm{fr},0}^\mathrm{u} \colon K(\mu,\varrho) \to \C^{3 \times 2}$ and $B_{\mathrm{fr},0}^\mathrm{s} \colon K_{\mathrm{fr}}(\mu,\varrho) \to \C^{3 \times 1}$ such that $\smash{B_{\mathrm{fr},0}^\mathrm{u}}(\lambda)$ is a basis of $\ker(P_{\mathrm{fr},-,0}(0;\lambda))$ for $\lambda \in K(\mu,\varrho)$ and $\smash{B_{\mathrm{fr},0}^\mathrm{s}}(\lambda)$ is a basis of $P_{\mathrm{fr},+,0}(0;\lambda)[\C^3]$ for $\lambda \in K_{\mathrm{fr}}(\mu,\varrho)$, respectively. Moreover, it follows from~\cite[Lemma~A.2]{DASLA} that $\smash{B_{\mathrm{fr},0}^{\mathrm{u}}}$ is analytic on $K(\mu,\varrho)^\circ$ and $\smash{B_{\mathrm{fr},0}^{\mathrm{s}}}$ is analytic on $K_{\mathrm{fr}}(\mu,\varrho)^\circ$.

Suppose that $\lambda \in K_{\mathrm{fr}}(\mu,\varrho)$ is a zero of the Evans function $\mathcal{E}_0$. Then, there exists a nontrivial solution $\Psi$ to~\eqref{e:ev_fr_reduced} that decays exponentially at a rate greater than $\eta_{\mathrm{fr},0}$ as $\xi \to \infty$ and grows at a rate of at most $\eta$ as $\xi \to -\infty$. Since $\mu < c_{\mathrm{fr},0}\eta < c_{\mathrm{fr},0}\eta_{\mathrm{fr},0}$ and the last component of $\Psi$ satisfies $w' = \lambda w/c_{\mathrm{fr},0}$, it must vanish. Thus, we have $\Psi=(u_\circ,u_\circ',0)^\top$, where $\widetilde{u}_\circ(\xi) = \re^{\eta_{\mathrm{fr},0} \xi} u_\circ(\xi)$ belongs to $H^2(\R)$ and solves the self-adjoint Sturm--Liouville problem
\begin{align} \label{e:Sturm-Liouville_2}
\widetilde u'' + \left(f'(u_{\mathrm{fr},0}) - \eta_{\mathrm{fr},0}^2\right)\widetilde u = \lambda \widetilde u.
\end{align}
The essential spectrum of the associated Sturm--Liouville operator lies to the left of $K_{\mathrm{fr}}(\mu,\varrho)$, since $f'(u_*) < 0$, $f'(a) = a(1-a)$, $0 < \eta < \eta_{\mathrm{fr},0}$, and $0 < \mu < \mu_{\mathrm{fr}}$. At $\lambda=0$, equation~\eqref{e:Sturm-Liouville_2} admits the solution
$\widetilde u_0(\xi)=\re^{c_{\mathrm{fr},0}\xi/2}u_{\mathrm{fr},0}'(\xi)$, which has no zeros by Propositions~\ref{prop:frontinterface_pulled} and~\ref{prop:frontinterface_pushed}. Applying~\cite[Theorem~5.5]{Sattinger}, we conclude that the Sturm--Liouville problem~\eqref{e:Sturm-Liouville_2} has no positive eigenvalues, while self-adjointness excludes nonreal eigenvalues.

Since $(-\infty,0] \cap K_{\mathrm{fr}}(\mu,\varrho) = \emptyset$ in the case of pulled invasion, we obtain that $\widetilde u_\circ=0$, $u_\circ=v_\circ=0$, and $\Psi=0$, contradicting the fact that $\Psi$ is nontrivial. Hence, the Evans function $\mathcal{E}_0$ possesses no zeros.

In the case of pushed invasion, Proposition~\ref{prop:frontinterface_pushed} and the fact that $a \in (0,\frac13)$ imply that $\Psi(\xi) = \U_{\mathrm{fr},0}'(\xi)$ is a nontrivial solution to~\eqref{e:ev_fr_reduced} at $\lambda = 0$ that decays at rate $\etaps^0 > \eta_{\mathrm{fr},0}$ as $\xi \to \infty$ and remains bounded as $\xi \to -\infty$. Hence, $0$ is a root of $\mathcal{E}_0$ and $0$ is also the largest eigenvalue of the Sturm--Liouville problem~\eqref{e:Sturm-Liouville_2}. Hence, there exists a constant $\lambda_0 > 0$ such that the remaining spectrum of the associated Sturm--Liouville operator lies to the left of $-\lambda_0$. Taking $0 < \mu < \min\{c_{\mathrm{fr},0} \eta - \eta^2,\lambda_0\}$, we conclude that $\mathcal{E}_0$ has no further zeros on $K_{\mathrm{fr}}(\mu,\varrho)$.

It remains to show that $0$ is a simple root of $\mathcal{E}_0$. Suppose that this is not the case. Then, by~\cite[Theorem~2.9]{KKS}, there exists a solution $\Psi_0$ to the generalized eigenvalue problem
\begin{align*}
\Psi_\xi &= A(u_{\mathrm{fr},0}(\xi),c_{\mathrm{fr},0},0,0) \Psi + \begin{pmatrix}0\\u_{\mathrm{fr},0}'(\xi)\\0\end{pmatrix},
\end{align*}
which decays at a rate greater than $\eta_{\mathrm{fr},0}$ as $\xi \to \infty$ and grows at a rate of at most $\eta$ as $\xi \to -\infty$. Since the last component of $\Psi_0$ satisfies $w'=0$, it must vanish. Consequently, the first component $\widetilde u$ of $\re^{\eta_{\mathrm{fr},0}\xi}\Psi_0$ belongs to $H^2(\R)$ and satisfies the inhomogeneous Sturm--Liouville problem
\begin{align} \label{e:Sturm-Liouville_2_inhom}
\widetilde u'' + \left(f'(u_{\mathrm{fr},0}) - \eta_{\mathrm{fr},0}^2\right)\widetilde u = \widetilde u_0.
\end{align}
However, since $\widetilde u_0$ is a nontrivial eigenfunction at $\lambda=0$, the self-adjointness of the Sturm--Liouville operator $\partial_\xi^2 + f'(u_{\mathrm{fr},0}) - \eta_{\mathrm{fr},0}^2 \colon H^2(\R) \to L^2(\R)$ implies that~\eqref{e:Sturm-Liouville_2_inhom} has no solution in $H^2(\R)$. We thus arrive at a contradiction, showing that $0$ is a simple root of $\mathcal{E}_0$ and completing the proof.
\end{proof}

Since the asymptotic coefficient matrix $A(a,c_{\mathrm{fr},0},0,0) + \eta_{\mathrm{fr},0}$ has a double eigenvalue zero in the case of pulled invasion, the weighted reduced eigenvalue problem~\eqref{e:ev_fr_reduced_right} does not admit an exponential dichotomy on $[0,\infty)$ at $\lambda = 0$. This reflects the presence of zero in the essential spectrum of the weighted linearization $\smash{\El_{\etalin,\etalin}[\u_0,\clin]}$ about the rest state $\u_0 = (a,0)^\top$. Nevertheless, exploiting the fact that $\U_{\mathrm{fr},0}'$ solves~\eqref{e:ev_fr_reduced} at $\lambda=0$, we can still exclude nontrivial bounded solutions to~\eqref{e:ev_fr_reduced_right} on $[0,\infty)$ whose initial values belong to $\ker(P_{\mathrm{fr},-,0}(0;0))$.

\begin{lemma}[No nontrivial critically weighted bounded solutions] \label{lem:noboundedsolpulled}
Let $a \in I_{\mathrm{fr}}$, $\gamma \in (0,4)$, and $\lambda = 0$. In the case of pulled invasion, the reduced eigenvalue problem~\eqref{e:ev_fr_reduced} admits no nontrivial solution $\Psi$ such that $\Psi(0) \in \ker(P_{\mathrm{fr},-,0}(0;0))$ and $\re^{\eta_{\mathrm{fr},0} \cdot} \Psi$ is bounded on $[0,\infty)$.
\end{lemma}
\begin{proof}
Since the last row of the coefficient matrix of~\eqref{e:ev_fr_reduced} vanishes at $\lambda=0$ and~\eqref{e:ev_fr_reduced_left} admits an exponential dichotomy on $(-\infty,0]$ for sufficiently small $\eta > 0$ by Proposition~\ref{prop:exp_di_front_interface}, we can choose a basis of solutions to~\eqref{e:ev_fr_reduced} of the form $\{\U_{\mathrm{fr},0}',\Psi_1,\Psi_2\}$. Here, $\re^{\eta \cdot} \Psi_1$ grows exponentially as $\xi \to -\infty$, $\U_{\mathrm{fr},0}'$ is bounded on $(-\infty,0]$, and $\re^{\eta \cdot} \Psi_2$ decays exponentially as $\xi \to -\infty$, with the last component of $\Psi_2$ identically equal to $1$. Let $\Psi$ be a solution to~\eqref{e:ev_fr_reduced} such that $\Psi(0) \in \ker(P_{\mathrm{fr},-,0}(0;0))$ and $\re^{\eta_{\mathrm{fr},0} \cdot} \Psi$ is bounded on $[0,\infty)$. Then, $\Psi$ must be a linear combination $c_1\U_{\mathrm{fr},0}' + c_2\Psi_2$ with $c_1,c_2 \in \C$. Since the last component of $\Psi_2$ is identically equal to $1$, boundedness of $\re^{\eta_{\mathrm{fr},0} \cdot} \Psi$ on $[0,\infty)$ implies that $c_2 = 0$. On the other hand, Proposition~\ref{prop:frontinterface_pulled} implies that $\re^{\eta_{\mathrm{fr},0} \cdot}\U_{\mathrm{fr},0}'$ grows linearly as $\xi \to \infty$, so we must also have $c_1 = 0$. Consequently, $\Psi = 0$, which completes the proof.
\end{proof}

\subsection{Eigenvalue problem along the pattern-forming front} \label{ssec:exp_di}

We establish exponential dichotomies and an associated Evans function for the full eigenvalue problem along the pattern-forming front
$\U_{\mathrm{fr},\eps} = (u_{\mathrm{fr},\eps},v_{\mathrm{fr},\eps},w_{\mathrm{fr},\eps})^\top$, whose first-order formulation reads
\begin{align} \label{e:ev_fr}
\Psi_\xi &= A(u_{\mathrm{fr},\eps}(\xi),c_{\mathrm{fr},\eps},\eps,\lambda) \Psi.
\end{align}
A point $\lambda \in \C$ is an eigenvalue of the operator $\El_{\eta_-,\eta_+}[\ufr,c_{\mathrm{fr},\eps}]$ if and only if there exists a nontrivial solution $\Psi$ to~\eqref{e:ev_fr} such that $\omega_{\eta_-,\eta_+}\Psi$ is $L^2$-localized, i.e., such that $\re^{\eta_-\cdot}\Psi$ belongs to $L^2((-\infty,0])$ and $\re^{\eta_+\cdot}\Psi$ belongs to $L^2([0,\infty))$. In the case of pulled invasion, the relevant choice of weights is $(\eta_-,\eta_+) = (0,\etalin)$, whereas for pushed invasion we consider $(\eta_-,\eta_+) = (0,\eta_*)$ and $(\eta_-,\eta_+) = (\eta,\eta_*)$ with $0<\eta\ll 1$; see~\eqref{e:defeta0} and Theorems~\ref{t: pulled complete} and~\ref{t: pushed complete}. To identify such solutions, we establish exponential dichotomies for~\eqref{e:ev_fr} and the weighted eigenvalue problem
\begin{align} \label{e:ev_fr_weighted}
\Psi_\xi &= \left(A(u_{\mathrm{fr},\eps}(\xi),c_{\mathrm{fr},\eps},\eps,\lambda) + \eta \right) \Psi
\end{align}
on $(-\infty,0]$ for $\lambda \in K(\mu,\varrho)$, as well as for the weighted eigenvalue problem
\begin{align} \label{e:ev_fr_weighted_etafr}
\Psi_\xi &= \left(A(u_{\mathrm{fr},\eps}(\xi),c_{\mathrm{fr},\eps},\eps,\lambda) + \eta_{\mathrm{fr},\eps}\right) \Psi
\end{align}
on $[0,\infty)$ for $\lambda \in K_{\mathrm{fr}}(\mu,\varrho)$, where we recall that $\eta_{\mathrm{fr},\eps}$ is given by~\eqref{e:defetafr}.

We begin with establishing an exponential dichotomy for system~\eqref{e:ev_fr} on $(-\infty,0]$. Since the coefficient matrix $A(u_{\mathrm{fr},\eps}(\xi),c_{\mathrm{fr},\eps},\eps,\lambda)$ converges to that of the shifted wave train eigenvalue problem as $\xi \to -\infty$, the exponential dichotomy for~\eqref{e:ev_wt}, obtained in Proposition~\ref{prop:spec_wt}, carries over to~\eqref{e:ev_fr} by~\cite[Lemma~3.4]{PAL}.

\begin{corollary}[Exponential dichotomy along the pattern-forming front on {$(-\infty,0]$}] \label{cor:spec_fr}
Take $a \in I_{\mathrm{fr}}$, $\gamma \in (0,4)$, and $\mu,\varrho > 0$. Provided $\eps > 0$ is sufficiently small, system~\eqref{e:ev_fr} admits for each $\lambda \in K(\mu,\varrho)$ to the right of $\Sigma(\El[\uwt,c_{\mathrm{fr},\eps}])$ an exponential dichotomy on $(-\infty,0]$ with rank-one projections $\widetilde{P}_{\mathrm{fr},-,\eps}(\xi;\lambda)$.
\end{corollary}

As for the eigenvalue problem along the wave train, the exponential dichotomy constants in Corollary~\ref{cor:spec_fr} cannot be chosen uniformly in $\lambda$ as $\lambda$ approaches $0 \in \Sigma(\El[\ufr,c_{\mathrm{fr},\eps}])$. However, by roughness of exponential dichotomies, the uniform dichotomies along the wave train and front interface, established in Propositions~\ref{prop:exp_di_wt_weighted} and~\ref{prop:exp_di_front_interface}, transfer to the weighted eigenvalue problem~\eqref{e:ev_fr_weighted} for $\eta > 0$ sufficiently small. Pasting arguments then yield an exponential dichotomy on $(-\infty,0]$ for~\eqref{e:ev_fr_weighted} with rank-one projections $P_{\mathrm{fr},-,\eps}(\xi;\lambda)$ and constants that are uniform in both $\lambda$ and $\eps$.

\begin{prop}[Uniform exponential dichotomy along the pattern-forming front on {$(-\infty,0]$}] \label{prop:exp_di_fr_eta}
Let $a \in I_{\mathrm{fr}}$, $\gamma \in (0,4)$, and $\varrho > 0$. For each $\eta > 0$  sufficiently small, there exist constants $C,\mu > 0$ such that, provided $0 < \eps \ll 1$, system~\eqref{e:ev_fr_weighted} admits for each $\lambda \in K(\mu,\varrho)$ an exponential dichotomy on $(-\infty,0]$ with $\lambda$- and $\eps$-independent constants and rank-$1$ projections $P_{\mathrm{fr},-,\eps}(\xi;\lambda)$, satisfying
\begin{align} \label{e:expdiprojest_eta}
\left\|P_{\mathrm{fr},-,\eps}(0;\lambda) - P_{\mathrm{fr},-,0}(0;\lambda)\right\| \leq C\eps |\log(\eps)|.
\end{align}
\end{prop}
\begin{proof}
For all $\nu > 0$ sufficiently small, the pointwise estimates in Proposition~\ref{prop:pointwise_estimates}, together with the approximations~\eqref{e:approx_pulled} and~\eqref{e:approx_pushed}, yield a $\lambda$- and $\eps$-independent constant $C_1 > 0$ such that
\begin{align*}
\left\|A(u_{\mathrm{fr},\eps}(\xi),c_{\mathrm{fr},\eps},\eps,\lambda) - A(u_{\mathrm{wt},\eps}(\xi+T_\eps),c_{\mathrm{fr},\eps},\eps,\lambda) \right\| &\leq C_1\eps, && \xi \in (-\infty,-\tau_{\nu,\eps}],\\
\left\|A(u_{\mathrm{fr},\eps}(\xi),c_{\mathrm{fr},\eps},\eps,\lambda) - A(u_{\mathrm{fr},0}(\xi),c_{\mathrm{fr},0},0,\lambda) \right\| &\leq C_1\eps|\log(\eps)|, && \xi \in [-\tau_{\nu,\eps},0]
\end{align*}
for $\lambda \in K(\mu,\varrho)$ and $0 < \eps \ll 1$, 
where $\tau_{\nu,\eps} = -\frac1\nu \log(\eps)$. Hence, by roughness of exponential dichotomies, cf.~\cite[Proposition~5.1]{COP}, there exist constants $C_2,\mu > 0$ such that, provided $0 < \eps \ll 1$, the exponential dichotomies established in Propositions~\ref{prop:exp_di_wt_weighted} and~\ref{prop:exp_di_front_interface} carry over to exponential dichotomies for system~\eqref{e:ev_fr_weighted} on $(-\infty,-\tau_{\nu,\eps}]$ and $[-\tau_{\nu,\eps},0]$, respectively, for each $\lambda \in K(\mu,\varrho)$. These dichotomies have $\lambda$- and $\eps$-independent constants and rank-one projections $Q_{\mathrm{fr},\pm,\eps}(\xi;\lambda)$ satisfying
\begin{align}
\left\|Q_{\mathrm{fr},-,\eps}(\xi;\lambda) - P_{\mathrm{wt},\eps}(\xi+T_\eps;\lambda)\right\| &\leq C_2 \eps, && \xi \in (-\infty,-\tau_{\nu,\eps}], \nonumber\\
\left\|Q_{\mathrm{fr},+,\eps}(\xi;\lambda) - P_{\mathrm{fr},-,0}(\xi;\lambda)\right\| &\leq C_2 \eps |\log(\eps)|, && \xi \in [-\tau_{\nu,\eps},0]. \label{e:projest_fr}
\end{align}
Combining these estimates with~\eqref{e:takeoffest} and~\eqref{e:takeoff3}, we obtain, provided $0 < \eps \ll \nu \ll 1$, that
\begin{align} \label{e:projest4}
\left\|Q_{\mathrm{fr},-,\eps}(-\tau_{\nu,\eps};\lambda) - Q_{\mathrm{fr},+,\eps}(-\tau_{\nu,\eps};\lambda)\right\| \leq \frac34
\end{align}
for all $\lambda \in K(\mu,\varrho)$. Thus, provided $0 < \eps \ll \nu \ll 1$, we can use the estimates~\eqref{e:projest_fr} and~\eqref{e:projest4} and apply~\cite[Lemmas~A.1 and~B.2]{BengeldeRijk2025} to paste the exponential dichotomies on $(-\infty,-\tau_{\nu,\eps}]$ and $[-\tau_{\nu,\eps},0]$ together. This yields an exponential dichotomy for system~\eqref{e:ev_fr_weighted} on $(-\infty,0]$ for each $\lambda \in K(\mu,\varrho)$, with $\lambda$- and $\eps$-independent constants and rank-one projections $P_{\mathrm{fr},-,\eps}(\xi;\lambda)$ satisfying
\begin{align*}
\left\|P_{\mathrm{fr},-,\eps}(0;\lambda) - Q_{\mathrm{fr},+,\eps}(0;\lambda)\right\| \leq C_3\eps,
\end{align*}
where $C_3 > 0$ is independent of $\lambda$ and $\eps$. Combining this estimate with~\eqref{e:projest_fr}, we obtain~\eqref{e:expdiprojest_eta}, completing the proof.
\end{proof}

Finally, we transfer the exponential dichotomy on $[0,\infty)$ for the reduced eigenvalue problem~\eqref{e:ev_fr_reduced_right}, established in Proposition~\ref{prop:exp_di_front_interface}, to the weighted eigenvalue problem~\eqref{e:ev_fr_weighted_etafr}.

\begin{prop}[Uniform exponential dichotomy along the pattern-forming front on {$[0,\infty)$}] \label{prop:exp_di_fr_etafr}
Take $a \in I_{\mathrm{fr}}$, $\gamma \in (0,4)$, and $\varrho > 0$. There exist  constants $C,\mu > 0$ such that, provided $0 < \eps \ll 1$, system~\eqref{e:ev_fr_weighted_etafr} admits for each $\lambda \in K_{\mathrm{fr}}(\mu,\varrho)$ an exponential dichotomy on $[0,\infty)$ with $\lambda$- and $\eps$-independent constants and rank-$1$ projections $P_{\mathrm{fr},+,\eps}(\xi;\lambda)$, satisfying
\begin{align}\left\|P_{\mathrm{fr},+,\eps}(0;\lambda) - P_{\mathrm{fr},+,0}(0;\lambda)\right\| \leq C\eps |\log(\eps)|. \label{e:expdiest_fr}
\end{align}
\end{prop}
\begin{proof}
The pointwise estimates in Proposition~\ref{prop:pointwise_estimates} and the approximations~\eqref{e:approx_pulled} and~\eqref{e:approx_pushed} yield a $\lambda$- and $\eps$-independent constant $C_1 > 0$ such that we have
\begin{align*}
\left\|A(u_{\mathrm{fr},\eps}(\xi),c_{\mathrm{fr},\eps},\eps,\lambda) + \eta_{\mathrm{fr},\eps} -  A(u_{\mathrm{fr},0}(\xi),c_{\mathrm{fr},0},0,\lambda) - \eta_{\mathrm{fr},0} \right\| &\leq C_1\eps|\log(\eps)|
\end{align*}
for $\xi \in [0,\infty)$, $\lambda \in K_{\mathrm{fr}}(\mu,\varrho)$, and $0 < \eps \ll 1$. The result now follows by Proposition~\ref{prop:exp_di_front_interface} and roughness of exponential dichotomies, cf.~\cite[Proposition~5.1]{COP}.
\end{proof}

\subsection{Point spectrum in the region \texorpdfstring{$K_{\mathrm{fr}}(\mu,\varrho)$}{Kfr(mu,rho)}} \label{sec:specKfr}

In this subsection, we determine the point spectra of the appropriately weighted linearizations of~\eqref{FHN} about the pattern-forming front in the compact region $K_{\mathrm{fr}}(\mu,\varrho)$. Following the strategy outlined in~\S\ref{sec:strategy}, we use the exponential dichotomies established in~\S\ref{ssec:exp_di} to construct an Evans function $\mathcal{E}_\eps$ whose zeros detect eigenvalues of the relevant weighted linearizations. By approximating $\mathcal{E}_\eps$ with the reduced Evans function $\mathcal{E}_0$, constructed in Proposition~\ref{prop:exp_di_front_interface} for the eigenvalue problem along the reduced front interface, we determine the point spectrum in $K_{\mathrm{fr}}(\mu,\varrho)$, leading to the following result.

\begin{thmlocal}[Point spectrum in the region $K_{\mathrm{fr}}(\mu,\varrho)$] \label{t:regionKfr}
Let $a \in I_{\mathrm{fr}}$, $\gamma \in (0,4)$, and $\varrho > 0$. For each sufficiently small $\eta > 0$, there exists a constant $\mu > 0$ such that, provided $0 < \eps \ll 1$, the operator $\El_{0,\eta_{\mathrm{fr},\eps}}[\ufr,c_{\mathrm{fr},\eps}]$ has no eigenvalues in $K_{\mathrm{fr}}(\mu,\varrho)$ to the right of $\Sigma(\El[\uwt,c_{\mathrm{fr},\eps}])$. Moreover, in the case of pushed invasion, the origin is an isolated, algebraically simple eigenvalue of $\El_{\eta,\eta_{\mathrm{fr},\eps}}[\ufr,c_{\mathrm{fr},\eps}]$.
\end{thmlocal}
\begin{proof}
For each sufficiently small $\eta > 0$, Proposition~\ref{prop:exp_di_fr_eta} yields a constant $\mu > 0$ such that, provided $0 < \eps \ll 1$, the weighted eigenvalue problem~\eqref{e:ev_fr_weighted} admits for each $\lambda \in K(\mu,\varrho)$ an exponential dichotomy on $(-\infty,0]$ with $\lambda$- and $\eps$-independent constants and rank-one projections $P_{\mathrm{fr},-,\eps}(\xi;\lambda)$ satisfying~\eqref{e:expdiprojest_eta}. Moreover, Corollary~\ref{cor:spec_fr} implies that, provided $0 < \eps \ll 1$, system~\eqref{e:ev_fr} admits for each $\lambda \in K(\mu,\varrho)$ to the right of $\Sigma(\El[\uwt,c_{\mathrm{fr},\eps}])$ an exponential dichotomy on $(-\infty,0]$ with rank-one projections $\smash{\widetilde{P}}_{\mathrm{fr},-,\eps}(\xi;\lambda)$. In particular, for $\lambda \in K(\mu,\varrho)$ to the right of $\Sigma(\El[\uwt,c_{\mathrm{fr},\eps}])$, the weighted and unweighted dichotomies on $(-\infty,0]$ both have stable rank one. Since the unweighted solutions decaying as $\xi \to -\infty$ also decay after multiplication by $\re^{\eta\xi}$, the corresponding two-dimensional unstable subspaces coincide. Hence, we have $\ker(\smash{\widetilde{P}}_{\mathrm{fr},-,\eps}(\xi;\lambda)) = \ker(P_{\mathrm{fr},-,\eps}(\xi;\lambda))$ for $\lambda \in K(\mu,\varrho)$ to the right of $\Sigma(\El[\uwt,c_{\mathrm{fr},\eps}])$. Finally, by Proposition~\ref{prop:exp_di_fr_etafr} the weighted eigenvalue problem~\eqref{e:ev_fr_weighted_etafr} admits for each $\lambda \in K_{\mathrm{fr}}(\mu,\varrho)$ an exponential dichotomy on $[0,\infty)$ with $\lambda$- and $\eps$-independent constants and rank-one projections $P_{\mathrm{fr},+,\eps}(\xi;\lambda)$ satisfying~\eqref{e:expdiest_fr}.

Now, let $\lambda \in K_{\mathrm{fr}}(\mu,\varrho)$ lie to the right of $\Sigma(\El[\uwt,c_{\mathrm{fr},\eps}])$. Then, $\lambda$ is an eigenvalue of $\El_{0,\eta_{\mathrm{fr},\eps}}[\ufr,c_{\mathrm{fr},\eps}]$ if and only if there exists a nontrivial solution $\Psi$ to~\eqref{e:ev_fr} such that $\Psi$ belongs to $L^2((-\infty,0])$ and $\re^{\eta_{\mathrm{fr},\eps}\cdot}\Psi$ belongs to $L^2([0,\infty))$. By the exponential dichotomies of systems~\eqref{e:ev_fr} and~\eqref{e:ev_fr_weighted_etafr} and the equality of the unstable subspaces, this is equivalent to $P_{\mathrm{fr},+,\eps}(0;\lambda)[\C^3] \cap \ker(P_{\mathrm{fr},-,\eps}(0;\lambda)) \neq \{0\}$. Similarly, a point $\lambda \in K_{\mathrm{fr}}(\mu,\varrho)$ is an eigenvalue of $\El_{\eta,\eta_{\mathrm{fr},\eps}}[\ufr,c_{\mathrm{fr},\eps}]$ if and only if the same intersection is nontrivial.

To determine whether this intersection is nontrivial, we construct an Evans function associated with the full eigenvalue problem and approximate it by the reduced Evans function $\mathcal{E}_0$, obtained in Proposition~\ref{prop:exp_di_front_interface}. To this end, we consider the continuous maps $\smash{B_{\mathrm{fr},0}^\mathrm{u}} \colon K(\mu,\varrho) \to \C^{3 \times 2}$ and $\smash{B_{\mathrm{fr},0}^\mathrm{s}} \colon K_{\mathrm{fr}}(\mu,\varrho) \to \C^{3 \times 1}$ from Proposition~\ref{prop:exp_di_front_interface} and recall that $\smash{\smash{B_{\mathrm{fr},0}^\mathrm{u}}(\lambda)}$ is a basis of $\ker(P_{\mathrm{fr},-,0}(0;\lambda))$ for $\lambda \in K(\mu,\varrho)$ and  $\smash{\smash{B_{\mathrm{fr},0}^\mathrm{s}}(\lambda)}$ is a basis of $P_{\mathrm{fr},+,0}(0;\lambda)[\C^3]$ for $\lambda \in K_{\mathrm{fr}}(\mu,\varrho)$. Define $\smash{\widetilde{B}}_{\mathrm{fr},\eps}^\mathrm{s}(\lambda) = P_{\mathrm{fr},+,\eps}(0;\lambda) \smash{B_{\mathrm{fr},0}^\mathrm{s}}(\lambda)$ for $\lambda \in K_{\mathrm{fr}}(\mu,\varrho)$ and $\smash{\widetilde{B}}_{\mathrm{fr},\eps}^\mathrm{u}(\lambda) = (I-P_{\mathrm{fr},-,\eps}(0;\lambda)) \smash{\smash{B_{\mathrm{fr},0}^\mathrm{u}}(\lambda)}$ for $\lambda \in  K(\mu,\varrho)$. Estimates~\eqref{e:expdiprojest_eta} and~\eqref{e:expdiest_fr}, together with compactness of $K_{\mathrm{fr}}(\mu,\varrho)$ and $K(\mu,\varrho)$, yield an $\eps$- and $\lambda$-independent constant $C_1 > 0$ such that
\begin{align} \label{e:bases_est}
\left\|\widetilde{B}_{\mathrm{fr},\eps}^\mathrm{s}(\lambda) - B_{\mathrm{fr},0}^\mathrm{s}(\lambda)\right\| \leq C_1\eps |\log(\eps)|
\end{align}
for $\lambda \in K_{\mathrm{fr}}(\mu,\varrho)$ and
\begin{align} \label{e:bases_est2}
\left\|\widetilde{B}_{\mathrm{fr},\eps}^\mathrm{u}(\lambda) - B_{\mathrm{fr},0}^\mathrm{u}(\lambda)\right\| \leq C_1\eps |\log(\eps)|
\end{align}
for $\lambda \in K(\mu,\varrho)$. Hence, provided $\eps > 0$ is sufficiently small, $\smash{\widetilde{B}}_{\mathrm{fr},\eps}^\mathrm{u}(\lambda)$ is a basis of $\ker(P_{\mathrm{fr},-,\eps}(0;\lambda))$ for $\lambda \in K(\mu,\varrho)$ and $\smash{\widetilde{B}}_{\mathrm{fr},\eps}^\mathrm{s}(\lambda)$ is a basis of $P_{\mathrm{fr},+,\eps}(0;\lambda)[\C^3]$ for $\lambda \in K_{\mathrm{fr}}(\mu,\varrho)$.

Showing that the Evans function $\lambda \mapsto \det\big(\widetilde B_{\mathrm{fr},\eps}^{\mathrm{u}}(\lambda) \mid \widetilde B_{\mathrm{fr},\eps}^{\mathrm{s}}(\lambda)\big)$ does not vanish thus implies that the intersection $\smash{P_{\mathrm{fr},+,\eps}(0;\lambda)[\C^3] \cap \ker(P_{\mathrm{fr},-,\eps}(0;\lambda))}$ is trivial and thus suffices to exclude eigenvalues. However, in the case of pushed invasion, we also aim to prove that $0$ is an isolated, algebraically simple eigenvalue of $\El_{\eta,\eta_{\mathrm{fr},\eps}}[\ufr,c_{\mathrm{fr},\eps}]$. Beyond an approximation estimate, this requires a root-counting argument and hence analyticity of the Evans function. We therefore carry out an additional construction to obtain an \emph{analytic} Evans function on a disk centered at the origin.

To this end, let $\mathcal{B}_{\mathrm{fr},-} \in \C^{3 \times 2}$ be a basis of $\smash{P_{\mathrm{fr},-,0}(0;0)[\C^3]^\perp}$. By continuity of $\smash{B_{\mathrm{fr},0}^\mathrm{u}}$, there exists a closed ball $\overline{B}_0(r_0) \subset K(\mu,\varrho)^\circ$, centered at the origin and with radius $r_0 \in (0,\mu)$, such that $\smash{\mathcal{B}_{\mathrm{fr},-}^* \smash{B_{\mathrm{fr},0}^\mathrm{u}}(\lambda)}$ is invertible for all $\lambda \in \overline{B}_0(r_0)$. Thus, estimate~\eqref{e:bases_est2} and~\cite[Lemma~A.2]{BengeldeRijk2025} imply that, provided $0 \leq \eps \ll 1$, the projection $Q_{\mathrm{fr},-,\eps}(\lambda)$ onto $P_{\mathrm{fr},-,0}(0;0)[\C^3]$ along $\ker(P_{\mathrm{fr},-,\eps}(0;\lambda))$ is well-defined and there exists a $\lambda$- and $\eps$-independent constant $C_2 > 0$ such that
\begin{align} \label{e:analyticproj_est}
\left\|Q_{\mathrm{fr},-,\eps}(\lambda) - Q_{\mathrm{fr},-,0}(\lambda)\right\| \leq C_2\eps|\log(\eps)|
\end{align}
for $\lambda \in \overline{B}_0(r_0)$. Since the subspace $\ker(P_{\mathrm{fr},-,\eps}(0;\lambda))$ is uniquely determined by~\cite[p.~19]{COP}, it follows from~\cite[Lemma~A.2]{DASLA} that it possesses an analytic basis. Hence, the map $Q_{\mathrm{fr},-,\eps} \colon B_0(r_0) \to \C^{3 \times 3}$ is analytic by~\cite[Lemma~A.3]{BengeldeRijk2025}.

In the case of pushed invasion, we have $0 \in K_{\mathrm{fr}}$ and, so, we obtain with similar arguments that there exists a closed ball $\overline{B}_0(r) \subset K_{\mathrm{fr}}(\mu,\varrho)^\circ$ of radius $r < r_0$ such that, provided $0 < \eps \ll 1$, the projection $Q_{\mathrm{fr},+,\eps}(\lambda)$ onto $P_{\mathrm{fr},+,\eps}(0;\lambda)[\C^3]$ along $\ker(P_{\mathrm{fr},+,0}(0;0))$ is well-defined and there exists a $\lambda$- and $\eps$-independent constant $C_3 > 0$ such that
\begin{align} \label{e:analyticproj_est2}
\left\|Q_{\mathrm{fr},+,\eps}(\lambda) - Q_{\mathrm{fr},+,0}(\lambda)\right\| \leq C_3\eps|\log(\eps)|
\end{align}
for $\lambda \in \overline{B}_0(r)$. Moreover, the map $Q_{\mathrm{fr},+,\eps} \colon B_0(r) \to \C^{3 \times 3}$ is analytic. The estimates~\eqref{e:analyticproj_est} and~\eqref{e:analyticproj_est2} imply that, provided $\eps > 0$ is sufficiently small, $\smash{B_{\mathrm{fr},\eps}^\mathrm{u}}(\lambda) := (I-Q_{\mathrm{fr},-,\eps}(\lambda))\smash{B_{\mathrm{fr},0}^\mathrm{u}}(\lambda)$ is a basis of $\ker(P_{\mathrm{fr},-,\eps}(0;\lambda))$ and $B_{\mathrm{fr},\eps}^\mathrm{s}(\lambda) = Q_{\mathrm{fr},+,\eps}(\lambda) \smash{B_{\mathrm{fr},0}^\mathrm{s}}(\lambda)$ is a basis of $P_{\mathrm{fr},+,\eps}(0;\lambda)[\C^3]$ for $\lambda \in \overline{B}_0(r)$. Moreover, the maps $\smash{B_{\mathrm{fr},\eps}^{\mathrm{s}}} \colon B_0(r) \to \C^{3 \times 1}$ and $\smash{B_{\mathrm{fr},\eps}^{\mathrm{u}}} \colon B_0(r) \to \C^{3 \times 2}$ are analytic, since $Q_{\mathrm{fr},\pm,\eps}$ and $\smash{B_{\mathrm{fr},0}^{\mathrm{u/s}}}$ are analytic by Proposition~\ref{prop:exp_di_front_interface}. Define the Evans function $\mathcal{E}_\eps \colon B_0(r) \to \C$ by
\begin{align*}
\mathcal{E}_\eps(\lambda) = \det\left(B_{\mathrm{fr},\eps}^{\mathrm{u}}(\lambda) \mid B_{\mathrm{fr},\eps}^{\mathrm{s}}(\lambda)\right).
\end{align*}
By Proposition~\ref{prop:exp_di_front_interface}, the reduced Evans function $\mathcal{E}_0$ has precisely one zero, a simple root at $\lambda=0$, in $\overline{B}_0(\frac12 r)$. Hence, provided $0 < \eps \ll 1$, estimates~\eqref{e:analyticproj_est} and~\eqref{e:analyticproj_est2} yield
\begin{align*}
\left|\mathcal{E}_\eps(\lambda) - \mathcal{E}_0(\lambda)\right| < |\mathcal{E}_0(\lambda)|
\end{align*}
for all $\lambda \in \partial B_0(\frac12 r)$. Thus, Rouch\'e's theorem implies that $\mathcal{E}_\eps$ has precisely one zero, counted with multiplicity, in $B_0(\frac12 r)$. On the other hand, $\U_{\mathrm{fr},\eps}'$ solves the eigenvalue problem~\eqref{e:ev_fr} at $\lambda = 0$, decays exponentially at rate $\etaps > \eta_{\mathrm{fr},\eps}$ as $\xi \to \infty$, and remains bounded on $(-\infty,0]$. Since $\eta>0$, we have $\U_{\mathrm{fr},\eps}'(0) \in P_{\mathrm{fr},+,\eps}(0;0)[\C^3] \cap \ker(P_{\mathrm{fr},-,\eps}(0;0))$, so $0$ is a zero of $\mathcal{E}_\eps$. Hence, it is the unique zero in $B_0(\frac12 r)$ and is simple. By~\cite[Theorem~2.9]{KKS}, the origin is an isolated, algebraically simple eigenvalue of $\El_{\eta,\eta_{\mathrm{fr},\eps}}[\ufr,c_{\mathrm{fr},\eps}]$. Moreover, $\El_{0,\eta_{\mathrm{fr},\eps}}[\ufr,c_{\mathrm{fr},\eps}]$ has no eigenvalues in $B_0(\frac12 r)$ to the right of $\Sigma(\El[\uwt,c_{\mathrm{fr},\eps}])$.

Finally, Proposition~\ref{prop:exp_di_front_interface} implies that $\mathcal{E}_0$ has no zeros on $K_{\mathrm{fr}}(\mu,\varrho) \setminus B_0(\frac12 r)$ in the pushed case, or on all of $K_{\mathrm{fr}}(\mu,\varrho)$ in the pulled case. Combining this with estimates~\eqref{e:bases_est} and~\eqref{e:bases_est2} and compactness of these sets, we find, provided $0 < \eps \ll 1$, that
\begin{align*}
\det\left(\widetilde B_{\mathrm{fr},\eps}^{\mathrm{u}}(\lambda) \mid \widetilde B_{\mathrm{fr},\eps}^{\mathrm{s}}(\lambda)\right) \neq 0
\end{align*}
for all $\lambda$ in the respective sets. Consequently, $P_{\mathrm{fr},+,\eps}(0;\lambda)[\C^3] \cap \ker(P_{\mathrm{fr},-,\eps}(0;\lambda)) = \{0\}$ throughout these sets. Together with the preceding argument near the origin, this shows that $\El_{0,\eta_{\mathrm{fr},\eps}}[\ufr,c_{\mathrm{fr},\eps}]$ has no point spectrum in $K_{\mathrm{fr}}(\mu,\varrho)$ to the right of $\Sigma(\El[\uwt,c_{\mathrm{fr},\eps}])$, completing the proof.
\end{proof}

\subsection{Point spectrum close to the origin for pulled invasion}

In the case of pushed invasion, the region $K_{\mathrm{fr}}(\mu,\varrho) \cup R_\eps(\varrho)$ covers the closed right-half plane, cf.~\eqref{e:defKfr} and~\eqref{e:defReps}. Hence, Proposition~\ref{prop:reduction} and Theorem~\ref{t:regionKfr} complete the stability analysis of the point spectrum. In contrast, for pulled invasion, these regions cover the closed right-half plane except for a small ball $B_0(2\mu)$ centered at the origin. It therefore remains to analyze the eigenvalue problem $\El_{0,\etalin}[\upl,\clin] \u = \lambda \u$ for $\lambda \in B_0(2\mu)$. Although Corollary~\ref{cor:spec_fr} provides an exponential dichotomy for the associated first-order system~\eqref{e:ev_fr} on $(-\infty,0]$ for $\lambda \in B_0(2\mu)$ to the right of $\Sigma(\El[\uwt,\clin])$, the weighted first-order system~\eqref{e:ev_fr_weighted_etafr} on $[0,\infty)$ does not admit an exponential dichotomy at $\lambda=0$. Indeed, by Theorem~\ref{t: existence pulled}, the asymptotic matrix $A(a,\clin,\eps,0) + \etalin$ has a double eigenvalue at zero. Consequently, the Evans-function arguments employed in~\S\ref{sec:specKfr} cannot be applied near the origin, and a different approach is required. Specifically, our strategy is to use the exponential dichotomy on $(-\infty,0]$ to reduce the eigenvalue problem to a boundary value problem on $[0,\infty)$. We then analyze this boundary value problem using far-field/core decomposition, taking inspiration from~\cite{AGspectral,PSInstability}, thereby exploiting the fact that $\U_{\mathrm{fr},\eps}'$ solves the eigenvalue problem at $\lambda=0$.

\begin{thmlocal}[Spectral analysis close to the origin] \label{t:pulledball}
Let $a \in I_{\mathrm{fr}}$ and $\gamma \in (0,4)$. There exists a constant $\mu_0 > 0$ such that, provided $0 < \eps \ll 1$, the operator $\El_{0,\etalin}[\upl,\clin]$ has no eigenvalues in $B_0(\mu_0)$ to the right of $\Sigma(\El[\uwt,\clin]) \cup \Sigma(\El_{\etalin,\etalin}[\u_0,\clin])$. Moreover, there is no nontrivial bounded solution $\u$ to the ODE $\El_{0,\etalin}[\upl,\clin]\u = 0$.
\end{thmlocal}
\begin{proof}
Recall from Corollary~\ref{cor:spec_fr} that, for $\mu_0 > 0$ and sufficiently small $\eps > 0$, system~\eqref{e:ev_fr} admits an exponential dichotomy on $(-\infty,0]$ with rank-one projections $\smash{\widetilde P_{\mathrm{fr},-,\eps}}(\xi;\lambda)$ for each $\lambda\in\smash{\overline B_0(\mu_0)}$ to the right of $\Sigma(\El[\uwt,\clin])$. As in the proof of Theorem~\ref{t:regionKfr}, there exist, provided  $0\leq\eps\ll\mu_0\ll1$, a one-dimensional subspace $E \subset \C^3$ and an analytic map $Q_{\mathrm{fr},-,\eps}\colon B_0(\mu_0)\to\C^{3\times3}$ such that $Q_{\mathrm{fr},-,\eps}(\lambda)$ is a projection onto $E$ and satisfies~\eqref{e:analyticproj_est} for $\lambda \in B_0(\mu_0)$. Moreover, it holds
\begin{align*}
\ker\big(Q_{\mathrm{fr},-,\eps}(\lambda)\big) = \ker\big(\widetilde{P}_{\mathrm{fr},-,\eps}(0;\lambda)\big)
\end{align*}
for each $0 < \eps \ll 1$ and all $\lambda\in B_0(\mu_0)$ to the right of $\Sigma(\El[\uwt,\clin])$. 

Let $\lambda\in B_0(\mu_0)$ lie to the right of $\Sigma(\El[\uwt,\clin])$. Then, $\lambda$ is an eigenvalue of $\El_{0,\etalin}[\upl,\clin]$ if and only if there exists a nontrivial solution $\Psi$ to~\eqref{e:ev_fr} such that $\Psi\in L^2((-\infty,0])$ and $\re^{\etalin\cdot}\Psi\in L^2([0,\infty))$. By the exponential dichotomy of~\eqref{e:ev_fr} on $(-\infty,0]$, the first condition is equivalent to $\Psi(0)\in\ker(Q_{\mathrm{fr},-,\eps}(\lambda))$. Thus, $\lambda$ is an eigenvalue if and only if the boundary value problem
\begin{align} \label{e:BVP}
\begin{cases}
\Psi_\xi=A(u_{\mathrm{fr},\eps}(\xi),\clin,\eps,\lambda)\Psi,
&\qquad \xi\geq0,\\
\Psi(0)\in\ker(Q_{\mathrm{fr},-,\eps}(\lambda))
\end{cases}
\end{align}
admits a nontrivial solution $\Psi$ with $\re^{\etalin\cdot}\Psi\in L^2([0,\infty))$. Using a far-field/core decomposition, we exclude nontrivial solutions $\Psi$ to~\eqref{e:BVP} for which $\re^{\etalin\cdot}\Psi$ is bounded on $[0,\infty)$ when $\lambda\in B_0(\mu_0)$ lies to the right of $\Sigma(\El_{\etalin,\etalin}[\u_0,\clin])$, and also at $\lambda=0$. This then establishes the desired result.

By Theorem~\ref{t: existence pulled}, there exist $\lambda$- and $\eps$-independent constants $C_0,\upsilon_0 > 0$ such that, provided $0 < \eps \ll 1$, we have
\begin{align} \label{e:asympmatrixexp}
\left\|A(u_{\mathrm{fr},\eps}(\xi),\clin,\eps,\lambda) - A(a,\clin,\eps,\lambda)\right\| \leq C_0\re^{-\upsilon_0\xi}
\end{align}
for $\xi \geq 0$ and $\lambda \in \C$. The eigenvalues of the asymptotic matrix $A(a,\clin,\eps,\lambda)$ are the roots of the dispersion relation $d_{\clin}(\lambda,\cdot)$. Since $d_{\clin}(\lambda,\nu-\etalin)$ has a nondegenerate pinched double root at $(\lambda,\nu)=(0,0)$ by Theorem~\ref{t: existence pulled}, the matrix $A(a,\clin,\eps,0)$ has an eigenvalue $-\etalin$ of algebraic multiplicity two and geometric multiplicity one. Using the expansion~\eqref{eq:lin_disp_rel_expansion} and analytic perturbation theory~\cite{Kato1995Perturbation}, we obtain analytic functions $\nu_\eps^\pm\colon B_0(\sqrt{\mu_0})\to\C$ satisfying
\begin{align*}
\nu_\eps^\pm(\zeta)=-\etalin\pm\rho_\eps\zeta+\mathrm{O}(\zeta^2),
\qquad \rho_\eps>0,
\end{align*}
such that $\nu_\eps^\pm(\zeta)$ are eigenvalues of $A(a,\clin,\eps,\zeta^2)$. For $\zeta \in B_0(\sqrt{\mu_0})$ and $0 < \eps \ll 1$, the third eigenvalue $\nu_\eps^0(\zeta)$ of $A(a,\clin,\eps,\zeta^2)$ remains close to the simple eigenvalue zero of $A(a,c_{\mathrm{fr},0},0,0)$ and satisfies $\Re\nu_\eps^\pm(\zeta)<\Re\nu_\eps^0(\zeta)$. 

Take $\lambda \in B_0(\mu_0)$ to the right of $\Sigma(\El_{\etalin,\etalin}[\u_0,\clin])$ and let $\zeta = \sqrt{\lambda}$ denote its principal square root. By the previous observations, it holds
\begin{align} \label{e:ordering}
\Re\nu_\eps^-(\zeta)<-\etalin<\Re\nu_\eps^+(\zeta)
<\Re\nu_\eps^0(\zeta).
\end{align}
Thus, the solutions of the asymptotic system
\begin{align} \label{e:asymptsys}
\Psi_\xi = A\big(a,\clin,\eps,\zeta^2\big)\Psi
\end{align}
that decay faster than $\re^{-\etalin\cdot}$ form a one-dimensional space spanned by $\smash{\Psi_\eps^-(\zeta)\re^{\nu_\eps^-(\zeta)\cdot}}$, where $\smash{\Psi_\eps^-(\zeta)}$ is an associated eigenvector, chosen analytically in $\zeta$ on $B_0(\sqrt{\mu_0})$ and continuously in $\eps$. At $\zeta=0$, the asymptotic system~\eqref{e:asymptsys} has a size-two Jordan block at $-\etalin$. Hence, the space of solutions $\Psi$ to~\eqref{e:asymptsys} such that $\Psi \smash{\re^{\etalin \cdot}}$ is bounded on $[0,\infty)$ is one-dimensional and spanned by 
$\smash{\Psi_\eps^-(0)\re^{-\etalin\cdot}}$.

Let $\chi_+ \colon [0,\infty) \to [0,1]$ be a smooth cutoff function that vanishes near $\xi=0$ and equals one for $\xi\geq1$. For $k\in\{0,1\}$ and $\upsilon>0$, define the weighted Sobolev spaces
\begin{align*}
H^k_\upsilon
:=\left\{g\colon \re^{\upsilon\cdot}g\in H^k\big([0,\infty)\big)\right\},
\qquad L^2_\upsilon:=H^0_\upsilon.
\end{align*}
Fix $\eta_0>0$ sufficiently small and set $\vartheta=\eta_{\mathrm{fr},0}+\eta_0$. We then choose $\eps_0,\mu_0>0$ sufficiently small that $\vartheta>\etalin$ and $\eta_0/2<\vartheta+\Re\nu_\eps^-(\zeta)<2\eta_0<\upsilon_0$ for all $0\leq\eps<\eps_0$ and $\zeta\in B_0(\sqrt{\mu_0})$. We make the ansatz
\begin{align} \label{e:Ansatz}
\Psi(\xi)=w(\xi)+\beta\chi_+(\xi)\Psi_\eps^-(\zeta)
\re^{\nu_\eps^-(\zeta)\xi},
\end{align}
with $w\in H^1_\vartheta$ and $\beta\in\C$. Substituting~\eqref{e:Ansatz} into~\eqref{e:BVP} gives the equation
\begin{align} \label{e:BVP2}
F(w,\beta;\eps,\zeta)=0,
\end{align}
where $F\colon H^1_\vartheta \times\C\times [0,\eps_0) \times B_0(\sqrt{\mu_0}) \to L^2_\vartheta\times E$ is given by
\begin{align*}
F(w,\beta;\eps,\zeta)
=\begin{pmatrix}
\big(\partial_\xi-A\big(u_{\mathrm{fr},\eps},\clin,\eps,\zeta^2\big)\big)
\big(w+\beta\chi_+\Psi_\eps^-(\zeta)
\re^{\nu_\eps^-(\zeta)\cdot}\big)\\
Q_{\mathrm{fr},-,\eps}\big(\zeta^2\big)w(0)
\end{pmatrix}.
\end{align*}
It follows from the continuous embedding $H^1([0,\infty)) \hookrightarrow C^0([0,\infty))$, analyticity of $Q_{\mathrm{fr},-,\eps}$, $\Psi_\eps^-$, and $\nu_\eps^-$, the ordering~\eqref{e:ordering}, and estimates~\eqref{e:analyticproj_est} and~\eqref{e:asympmatrixexp} that
$F$ is a well-defined bounded operator, which is analytic in $\zeta$ for fixed $\eps$, and converges to $F(\cdot,\cdot;0,0)$ in operator norm as $(\eps,\zeta)\to(0,0)$. The boundary condition is exactly $Q_{\mathrm{fr},-,\eps}(\zeta^2)w(0)=0$, since $\chi_+(0)=0$. For $\lambda \in B_0(\mu_0)$ to the right of $\Sigma(\El_{\etalin,\etalin}[\u_0,\clin])$ and $\zeta = \sqrt{\lambda}$, and also for $\zeta=\lambda=0$, arguments analogous to those in~\cite[Remark~4.7]{AGspectral}
and~\cite[Proposition~5.11]{PSInstability} show that every solution $\Psi$ to~\eqref{e:BVP} for which $\re^{\etalin\cdot}\Psi$ is bounded on $[0,\infty)$ admits a unique decomposition~\eqref{e:Ansatz}. Consequently, for such $\lambda$ and $\zeta$, the boundary value problem~\eqref{e:BVP} has a solution $\Psi$ such that $\re^{\etalin\cdot}\Psi$ is bounded on $[0,\infty)$ if and only if there is a corresponding solution $(w,\beta) \in H^1_\vartheta \times \C$ to~\eqref{e:BVP2}, determined by the far-field/core decomposition~\eqref{e:Ansatz}.

It remains to prove that $F(\cdot,\cdot;\eps,\zeta)$ is invertible. First, consider the map $\partial_\xi-A(u_{\mathrm{fr},0},c_{\mathrm{fr},0},0,0)\colon H^1_\vartheta \to L^2_\vartheta$. No boundary condition is imposed, so the boundary subspace at $\xi=0$ is $\C^3$. Moreover, all three eigenvalues of $A(a,c_{\mathrm{fr},0},0,0)$ have real part greater than $-\vartheta$. Hence, this operator is Fredholm of index $3-3=0$; cf.~\cite[Section~6]{SSMorse}. Adding the boundary equation with values in the one-dimensional space $E$ decreases the index by one, while adjoining the scalar unknown $\beta$ increases it by one. Thus, the Fredholm bordering lemma implies that $F(\cdot,\cdot;0,0)$ is Fredholm of index zero.

If $(w,\beta) \in H^1_\vartheta \times \C$ solve $F(w,\beta;0,0)=0$, then $\Psi$, given by~\eqref{e:Ansatz}, solves~\eqref{e:BVP} at $(\eps,\lambda) = (0,0)$ and $\Psi \re^{\eta_{\mathrm{fr},0}\cdot}$ is bounded on $[0,\infty)$. Lemma~\ref{lem:noboundedsolpulled} therefore gives $\Psi=0$, implying $\beta=0$ and $w=0$. Hence, $F(\cdot,\cdot;0,0)$ is injective and therefore invertible. Operator-norm convergence and robustness of invertibility now imply, provided that $\eps_0,\mu_0>0$ are sufficiently small, that $F(\cdot,\cdot;\eps,\zeta)$ remains invertible for all $\eps \in [0,\eps_0)$ and $\zeta \in B_0(\sqrt{\mu_0})$. 

Consequently, $w=\beta=0$ is the only solution $(w,\beta) \in H^1_\vartheta \times \C$ of~\eqref{e:BVP2} for $\eps \in [0,\eps_0)$ and $\zeta\in B_0(\sqrt{\mu_0})$. The boundary value problem~\eqref{e:BVP} therefore admits no nontrivial solution $\Psi$ such that $\Psi\re^{\etalin \cdot}$ is bounded for all $\lambda\in B_0(\mu_0)$ to the right of $\Sigma(\El_{\etalin,\etalin}[\u_0,\clin])$, nor at $\lambda=0$. Therefore, $\El_{0,\etalin}[\upl,\clin]$ has no eigenvalues in $B_0(\mu_0)$ to the right of
$\Sigma(\El[\uwt,\clin])\cup\Sigma(\El_{\etalin,\etalin}[\u_0,\clin])$.
\end{proof}

\subsection{Proof of main results}

Having completed the spectral stability analysis of the relevant weighted linearizations of~\eqref{FHN} about the pattern-forming front, we can now conclude the proofs of our main results.

\begin{proof}[Proofs of Theorems~\ref{t: pulled complete} and~\ref{t: pushed complete}]
The first assertion was proved in~\cite[Theorem~1.2]{FHNSpectralWT}, while the second was established in~\cite[\S6]{CarterScheel}; see also~\cite[Remark~2.1]{FHNPushed}. Finally, the last assertion follows by combining Proposition~\ref{prop:reduction} and Theorems~\ref{t:regionKfr} and~\ref{t:pulledball}.
\end{proof}

\appendix

\section{The general eigenvalue problem} \label{app:1}

Let $\u(x,t) = \utw(x-ct)$ be a traveling-wave solution to the FHN system~\eqref{e: FHN RD} with bounded smooth profile function $\utw \colon \R \to \R^2$ and wave speed $c > 0$. Writing $\utw = (u_{\mathrm{tw}},w_{\mathrm{tw}})^\top$ and $\u = (u,w)^\top$, the eigenvalue problem
\begin{align*}
\El[\utw,c] \u = \lambda \u
\end{align*}
can be reformulated as a first-order problem in $\Psi = (u,u_\xi,w)$, which reads
\begin{align} \label{e:ev_tw}
\Psi_\xi &= A(u_{\mathrm{tw}}(\xi),c,\eps,\lambda) \Psi, \qquad A(u,c,\eps,\lambda) = \begin{pmatrix} 0 & 1 & 0 \\ \lambda - f'(u) & -c & 1 \\ -\frac{\eps}{c} & 0 & \frac{1}{c}\left(\eps\gamma + \lambda\right)\end{pmatrix}.
\end{align}
We show that, for $\lambda > 0$ sufficiently large, system~\eqref{e:ev_tw} possesses an exponential dichotomy on $\R$.

\begin{lemma}[Asymptotic Morse index] \label{lem:lambda_large}
Let $c,\eps,\gamma > 0$. Let $u_{\mathrm{tw}} \colon \R \to \R$ be bounded. Provided $\lambda > 0$ is sufficiently large, system~\eqref{e:ev_tw} possesses an exponential dichotomy on $\R$ with projections of rank $1$.
\end{lemma}
\begin{proof}
Let $\lambda\geq 1$. Rescaling $\widetilde{\xi} = \sqrt{\lambda} \, \xi$, $\widetilde{u} = u$, $\sqrt{\lambda} \,\widetilde{v} = v$, and $\widetilde{w} = w$, we arrive at the system
\begin{align}
\Psi_\xi = \left(A_1(\lambda) + \frac{1}{\sqrt{\lambda}}A_2(u_{\mathrm{tw}}(\xi/\sqrt{\lambda}),\eps,\lambda)\right) \Psi, \label{e:rescaled_tw}
\end{align}
where we dropped the tildes and we denote
\begin{align*}
A_1(\lambda) = \begin{pmatrix} 0 & 1 & 0 \\ 1 & 0 & 0 \\ 0 & 0 & \frac{\sqrt{\lambda}}{c}
\end{pmatrix}, \qquad A_2(u,\eps,\lambda) = \begin{pmatrix} 0 & 0 & 0 \\ - \frac{f'(u)}{\sqrt{\lambda}} & -c & \frac{1}{\sqrt{\lambda}} \\ -\frac{\eps}{c} & 0 & \frac{\eps\gamma}{c}\end{pmatrix}.
\end{align*}
The hyperbolic block-diagonal matrix $A_1(\lambda)$ possesses the eigenvalues $\pm 1$ and $\sqrt{\lambda}/c \geq 1/c$. Hence, system $\Psi_\xi = A_1(\lambda) \Psi$ possesses an exponential dichotomy on $\R$ with $\lambda$-independent constants and projections of rank $1$. Boundedness of the profile $u_{\mathrm{tw}}$ and roughness of exponential dichotomies, cf.~\cite[Proposition~5.1]{COP}, then imply that, provided $\lambda \geq 1$ is sufficiently large, system~\eqref{e:rescaled_tw} admits an exponential dichotomy on $\R$ with projections of rank $1$.
\end{proof}

	\bibliographystyle{abbrv}
	\bibliography{sfbib}

\end{document}